\documentclass[10pt,journal,onecolumn]{IEEEtran}

\usepackage{amsmath,amssymb,amsthm}
\usepackage{booktabs}
\usepackage{cite}
\usepackage[hidelinks,bookmarks=false]{hyperref}

\allowdisplaybreaks

\newtheorem{theorem}{Theorem}
\newtheorem{lemma}[theorem]{Lemma}
\newtheorem{proposition}[theorem]{Proposition}
\newtheorem{corollary}[theorem]{Corollary}
\newtheorem{remark}[theorem]{Remark}
\newtheorem{example}[theorem]{Example}
\newtheorem{definition}[theorem]{Definition}

\newcommand{\F}{\mathbb{F}}
\newcommand{\Tr}{\operatorname{Tr}}
\newcommand{\wt}{\operatorname{wt}}
\newcommand{\supp}{\operatorname{supp}}
\newcommand{\rank}{\operatorname{rank}}
\newcommand{\rad}{\operatorname{rad}}
\newcommand{\C}{\mathcal{C}}
\newcommand{\zetaT}{\zeta_3}

\title{Trace-Punctured Ternary Codes from Planar Functions}

\author{Haibo Liu, Keli Pu, and Qunying Liao%
\thanks {The work of H.B. Liu is supported by the Sichuan Natural Science Foundation with NO.2026NSFSC0138, the work of K.L. Pu is supported by the Natural Science Foundation of China with No.12361001, the work of Q.Y. Liao is supported by the Natural Science Foundation of China with No.12471494.}
\thanks{H. Liu is with the School of Applied Mathematics, Chengdu University of Information Technology, Chengdu, China (e-mail: liuhaibo@cuit.edu.cn).}%
\thanks{K. Pu is with School of Mathematics, Aba Teachers University, Sichuan, China.(e-mail: pukeli@abtu.edu.cn)}%
\thanks{Q. Liao is with School of Mathematical Sciences, Sichuan Normal University, Chengdu, China (e-mail: qunyingliao@sicnu.edu.cn).}}

\begin{document}

\maketitle

\begin{abstract}
We construct few-weight ternary linear codes by retaining nonzero trace layers of planar graph codes. We work over ternary fields of even
extension degree at least four, with planar functions that vanish at the origin and have weakly regular nonzero components. A single layer gives six nonzero weights. Keeping both gives seven. The parameters and weight distributions depend only on the extension degree, and both dual distances are exactly five. We also study codimension-two slices. If the dual phases are nondegenerate quadratic forms and the evaluation kernel has size three, eight counts determine the weight distribution. These counts pair the types of the restricted forms with the Walsh signs of the components. Planar monomials and trinomials illustrate the constructions, and coordinate transitivity yields support designs for Dembowski--Ostrom sources.
\end{abstract}


\section{Introduction}
Linear codes detect and correct errors in transmitted or stored information. An $[n,k,d]$ linear code over $\F_p$ is a $k$-dimensional subspace of $\F_p^n$ with minimum Hamming distance $d$. Its weight distribution counts the codewords of each weight, and the MacWilliams
identities relate this distribution to that of the dual. Determining these distributions, along with the dimensions and minimum distances,
is a basic problem in coding theory~\cite{MacWilliamsSloane1977,HuffmanPless2003}.

When only a few distinct nonzero weights occur, we call the code a few-weight code. Such codes often have additional combinatorial
structure. Projective two-weight codes are closely connected with strongly regular graphs, and the Assmus--Mattson theorem gives sufficient
conditions for codeword supports of a given weight to form designs~\cite{AssmusMattson1969,AssmusKey1992}. Few-weight codes also
arise in authentication and secret sharing. These connections motivate constructions with explicit weight
distributions~\cite{CarletDingYuan2005,LiMesnager2020}.

One way to construct a few-weight code is to choose a defining set. Let $K=\F_{p^m}$, where $p$ is prime, and choose a set $D=\{d_1,\ldots,d_n\}\subseteq K$. The associated trace code is
\[\C_D=\left\{\bigl(\Tr_{K/p}(ad_1),\ldots,\Tr_{K/p}(ad_n)\bigr): a\in K\right\}.\]
The set $D$ fixes the length. For a nonzero parameter, the weight is the number of points of $D$ outside the corresponding trace hyperplane, so
the choice of $D$ determines which intersections must be counted. Ding surveyed this construction for Boolean functions and showed how their
supports and Walsh spectra determine the resulting binary codes~\cite{Ding2016}. Li and Mesnager reviewed a wider range of constructions from cryptographic functions~\cite{LiMesnager2020}.

Supports and level sets of functions are natural choices for $D$. For bent and plateaued functions, restricted Walsh spectra can give the
required intersection numbers~\cite{Carlet2021,LiMesnager2020}. A defining set can also lie in $K^2$. Given $F:K\to K$ and $S\subseteq K$, the
graph points $\{(x,F(x)):x\in S\}$ give the code
\[\left\{\bigl(\Tr_{K/p}(ax+bF(x))\bigr)_{x\in S}:a,b\in K\right\}.\]
Appending a leading $1$ to each defining point gives the extended graph points $(1,x,F(x))$. The Walsh transforms of the components govern the weights, and linear dependencies among the defining points govern the dual distance.

In odd characteristic, a planar function is perfect nonlinear and has bent nonzero components. These are the functions $x\mapsto\Tr_{K/p}(bF(x))$ with $b\ne0$. Planarity also restricts additive relations among graph points.
Planar Dembowski--Ostrom polynomials have nondegenerate quadratic components~\cite{DembowskiOstrom1968}. The Coulter--Matthews family
includes nonquadratic planar monomials in characteristic three whose components are weakly regular~\cite{CoulterMatthews1997,HuZhangShao2017}.

Carlet, Ding, and Yuan constructed codes from perfect nonlinear mappings and studied their parameters, duals, and secret-sharing
schemes~\cite{CarletDingYuan2005}. Yuan, Carlet, and Ding then determined the weight distribution for a class of codes from known planar
functions~\cite{YuanCarletDing2006}. Using value distributions and a group action, Wu, Yang, and Feng treated arbitrary planar functions in odd
dimension and obtained corresponding results in even dimension under additional hypotheses~\cite{WuYangFeng2024}.

Other constructions select coordinates using trace conditions. Wu, Li, and Zeng evaluated planar functions on nonzero elements of trace zero and obtained three-weight codes in odd characteristic~\cite{WuLiZeng2020}. Wu and Pan used a homogeneous trace equation on tuples and studied both the resulting codes and their punctured versions, as well as related covering codes~\cite{WuPan2025}. Xiang, Tang, and Ding studied
shortened codes from APN and PN functions, determining their weight distributions and giving dual parameters in several
cases~\cite{XiangTangDing2022}. Tang, Ding, and Xiong connected codes from differentially uniform functions with
$t$-designs~\cite{TangDingXiong2020}.

For explicit calculations, Coulter evaluated Weil sums for planar monomials by solving a linearized permutation
equation~\cite{Coulter1998a,Coulter1998b}. Further sources of planar functions include the trinomials on cubic and quartic extensions of
Chen and Mesnager~\cite{ChenMesnager2023} and the characteristic-three examples of Andreoli et al., including a sporadic trinomial over
$\F_{3^6}$~\cite{AndreoliEtAl2025}. These families motivate a construction whose parameters can be derived uniformly.

Our aim is to construct few-weight codes with dual distance at least $5$. For a defining-set code, the dual distance is the smallest number of
linearly dependent generator columns~\cite{HuffmanPless2003}. We therefore look for a coordinate set that permits a weight calculation and preserves independence among every set of at most four columns. We use the affine trace layer $H_t=\{x:\Tr(tx)=1\}$ or the union $D_t^{\times}=\{x:\Tr(tx)\ne0\}$, where $t\in\F_{3^m}^*$. These selections retain one third or two thirds of the graph coordinates, respectively. Table~\ref{tab:related-work} compares their defining sets, numbers of nonzero weights, and dual distances with those of related constructions.
\begin{table}[!t]
\centering
\caption{Defining Sets, Weight Counts, and Dual Distances of Codes from Planar Functions}
\label{tab:related-work}
\footnotesize
\setlength{\tabcolsep}{4pt}
\begin{tabular}{@{}p{0.19\linewidth}p{0.34\linewidth}p{0.20\linewidth}p{0.21\linewidth}@{}}
\toprule
Reference & Defining set or coordinate selection & No. of nonzero weights & Dual minimum distance\\
\midrule
Carlet et al.~\cite{CarletDingYuan2005}
  & Graph points $(x,F(x))$, $x\in\F_{p^m}^*$
  & Weight bounds
  & $\geq3$ under the projectivity condition. $4$ for ternary planar monomials.\\
  & Extended graph points $(1,x,F(x))$, $x\in\F_{p^m}$
  & Weight bounds
  & $5$ for $p=3$.\\
\addlinespace[2pt]
Yuan et al.~\cite{YuanCarletDing2006}
  & Graph points $(x,F(x))$, $x\in\F_{p^m}^*$, for the planar polynomials studied
  & $3$ for odd $m$. $5$ for even $m$ in the Gold case.
  & $4$ for the ternary monomial cases by~\cite{CarletDingYuan2005}.\\
\addlinespace[2pt]
Wu et al.~\cite{WuLiZeng2020}
  & Nonzero $x\in\F_{p^m}$ with $\Tr_{p^m/p}(x)=0$,
    evaluated via a DO- or CM-type function (Eq.~(3))
  & $3$ (Theorems~1 and~2)
  & $\geq2$ in the proof of Theorem~1. Exact value $2$ follows from the construction.$^\dagger$\\
\addlinespace[2pt]
Wu et al.~\cite{WuYangFeng2024}
  & Graph points $(x,F(x))$, $x\in\F_{p^m}^*$
  & $3$ for odd $m$. $5$ for even $m$ under the stated hypotheses.
  & $\geq3$ under the projectivity condition.\\
  & Extended graph points $(1,x,F(x))$, $x\in\F_{p^m}$
  & $4$ for odd $m$. $6$ for even $m$ under the stated hypotheses.
  & $5$ for $p=3$, as cited in the proof of Theorem~4.\\
\addlinespace[2pt]
Xiang et al.~\cite{XiangTangDing2022}
  & Extended graph of $x^2$ shortened on $T\subseteq\F_{p^m}$, $|T|=1$ or $2$
  & $3$ for odd $m$. $5$ for even $m$.
  & $4$ for $|T|=1$ and $3$ for $|T|=2$ in ternary Examples~41--44.\\
  & Extended graph of $x^2$ or a planar Gold monomial shortened on $T=\F_p$
  & Up to $3$ for odd $m$ and up to $5$ for even $m$.
  & $3$ and $2$ in the ternary square-function Examples~51 and~52, respectively.\\
\addlinespace[2pt]
Wu and Pan~\cite{WuPan2025}
  & {\raggedright Nonzero tuples $(x_i)_{i=1}^k$ in $\F_{p^m}^k$ with
    $\Tr_{p^m/p}(\sum_{i=1}^k r_i x_i)=0$, for odd $p$ and
    $r_i\in\F_{p^m}^*$. Evaluation uses DO- or CM-type planar functions.\par}
  & $k+2$ for odd $m$ and $2k+1$ for even $m$ (Theorem~1)
  & $2$ follows from the construction.$^\dagger$\\
  & One representative per $\F_p^*$-orbit in the same defining set
  & $k+2$ for odd $m$ and $2k+1$ for even $m$ (Corollary~1)
  & Exact value not reported.\\
\addlinespace[2pt]
This paper
  & Graph points $(x,F(x))$, $x\in H_t$
  & $6$
  & $5$ (Theorem~\ref{thm:main}).\\
  & Extended graph points $(1,x,F(x))$, $x\in D_t^{\times}$
  & $7$
  & $5$ (Theorem~\ref{thm:nonzero-trace-main}).\\
\bottomrule
\end{tabular}
\par\smallskip
\begin{minipage}{0.94\linewidth}
\footnotesize
The comparison covers odd characteristic and extension degrees $m\geq3$.
In the square-function case with $p=3$ and $m=2$, the trace-zero codes
in~\cite{WuLiZeng2020,WuPan2025} with one input variable have one
nonzero weight, and shortening on two coordinates in~\cite{XiangTangDing2022}
gives four nonzero weights.
$^\dagger$ The exact value $2$ follows because the unpunctured codes have
nonzero columns, and negating a nonzero defining point or tuple gives
a distinct coordinate with a proportional column.
For a graph code, the projectivity condition means that no two defining
columns are proportional over the base field.
\end{minipage}
\end{table}

Let $F:\F_{3^m}\to\F_{3^m}$ be componentwise weakly regular and planar, with $F(0)=0$ and even $m\geq4$. The code on $H_t$ has six nonzero weights, and the code on $D_t^{\times}$ has seven. Character orthogonality gives the possible weights, and planarity supplies the dual-distance bound needed to compute their multiplicities from factorial moments. Both distributions depend only on $m$. The MacWilliams identities give the
exact dual distance of $5$ for both codes. For codimension-two slices, eight counts of restricted quadratic-form types and component Walsh signs determine the distribution when the dual phases are nondegenerate quadratic forms and the evaluation kernel has size three. Computations
for planar monomials and trinomials verify the formulas. For Dembowski--Ostrom sources, coordinate transitivity also yields support
designs.

The rest of the paper is organized as follows. Section~II reviews the finite-field and coding-theoretic tools. Section~III develops the trace-layer constructions. Section~IV presents the polynomial families and computational examples, Section~V gives applications, and Section~VI concludes the paper.

\section{Preliminaries}
\label{sec:preliminaries}

We first recall the trace characters and Walsh transforms used to compute weights. We then review planarity and quadratic components.
The final subsection explains how column independence gives the weight moments and how the MacWilliams transform recovers the dual distribution.

\subsection{Trace characters and Walsh transforms}
\label{subsec:trace-walsh}

Let $q=3^m$, with $m$ a positive integer. We write $\Tr=\Tr_{q/3}$ for the absolute trace from $\F_q$ to $\F_3$, so that
\[\Tr(x)=x+x^3+\cdots+x^{3^{m-1}}.\]
The pairing $(x,y)\mapsto\Tr(xy)$ is nondegenerate. Thus every $\F_3$-linear functional on $\F_q$ has a unique representation
$x\mapsto\Tr(ax)$~\cite{LidlNiederreiter1997}.

Fix $\zetaT=\exp(2\pi\sqrt{-1}/3)$ and let $\chi(x)=\zetaT^{\Tr(x)}$ be the canonical additive character. The orthogonality relations over $\F_3$ and $\F_q$ are
\[\frac{1}{3}\sum_{u\in\F_3}\zetaT^{uy}=\begin{cases}1,&y=0,\\0,&y\ne0,\end{cases}\qquad
 \sum_{a\in\F_q}\chi(ax) =\begin{cases}q,&x=0,\\0,&x\ne0,\end{cases}\]
Here $y\in\F_3$ and $x\in\F_q$. We use these identities to impose trace
conditions in character sums~\cite{LidlNiederreiter1997}.

For $f:\F_q\to\F_3$, we use the Walsh transform
\[W_f(y)=\sum_{x\in\F_q}\zetaT^{f(x)-\Tr(yx)},\qquad y\in\F_q.\]
We call $f$ bent if $|W_f(y)|=3^{m/2}$ for every $y$. Given a map $F:\F_q\to\F_q$, let $f_b(x)=\Tr(bF(x))$ and $W_b=W_{f_b}$ for
$b\in\F_q^*$. These are the component transforms that enter the graph-code construction~\cite{CarletDingYuan2005,WuYangFeng2024}.
The next definition specifies their magnitude and phase under the hypotheses used here.

\subsection{Planar functions and quadratic components}
\label{subsec:planar-quadratic}

\begin{definition}[Planarity and weak regularity]~\cite{WuYangFeng2024}
\label{def:planar-weakly-regular}
We call a map $F:\F_q\to\F_q$ planar if $D_hF(x)=F(x+h)-F(x)$ is a permutation of $\F_q$ for every $h\in\F_q^*$. Such a map is also called
perfect nonlinear~\cite{CoulterMatthews1997,CarletDingYuan2005}.

When $m$ is even, a planar map $F$ is componentwise weakly regular if, for each $b\in\F_q^*$, there are $\epsilon_b\in\{1,-1\}$ and a function
$f_b^*:\F_q\to\F_3$ such that
\begin{equation}
 W_b(y)=\epsilon_b3^{m/2}\zetaT^{f_b^*(y)}\qquad\text{for every }y\in\F_q.\label{eq:weakly-regular-walsh}
\end{equation}
The function $f_b^*$ is called the dual phase of $f_b$.
\end{definition}

Planarity is equivalent to the bentness of every nonzero component $f_b$~\cite{CarletDingYuan2005,WuYangFeng2024}. In even dimension,
\eqref{eq:weakly-regular-walsh} gives the additional phase information needed for the weight calculation. We now recall how quadratic
components supply this information.

A quadratic form $Q:\F_q\to\F_3$ satisfies $Q(cx)=c^2Q(x)$ for $c\in\F_3$ and has an $\F_3$-bilinear polar form $B_Q(x,y)=Q(x+y)-Q(x)-Q(y)$. Its radical and rank are
\[\rad(Q)=\{x\in\F_q:B_Q(x,y)=0\text{ for every }y\in\F_q\},\qquad \rank(Q)=m-\dim_{\F_3}\rad(Q).\]
The form is nondegenerate if its radical is zero. For even $m$, such a form is weakly regular bent. Its Walsh sign is determined by the square
class of the determinant of a symmetric matrix representing the form~\cite{LidlNiederreiter1997,CarletDingYuan2005}.

A Dembowski--Ostrom polynomial has the form $F(X)=\sum_{i,j}a_{ij}X^{3^i+3^j}$. Its polar map $B_F(x,y)=F(x+y)-F(x)-F(y)$ is $\F_3$-bilinear, so its components $f_b$ are quadratic forms~\cite{DembowskiOstrom1968,CarletDingYuan2005}. If $F$ is planar, these forms are nondegenerate. Hence planar Dembowski--Ostrom polynomials satisfy Definition~\ref{def:planar-weakly-regular} when $m$ is even. The Coulter--Matthews planar monomials also have weakly regular components~\cite{HuZhangShao2017}.

The trace pairing also gives a useful representation of quadratic forms. Write an $\F_3$-linear endomorphism of $\F_q$ as
$L(X)=\sum_{i=0}^{m-1}a_iX^{3^i}$. Its adjoint $L^*$ is characterized by $\Tr(yL(x))=\Tr(xL^*(y))$. Using
\[\Tr(ux^{3^i})=\Tr(u^{3^{m-i}}x),\qquad 0\leq i<m,\]
we obtain $L^*(Y)=\sum_{i=0}^{m-1}a_i^{3^{m-i}}Y^{3^{m-i}}$ as a map on $\F_q$~\cite{LidlNiederreiter1997}. In particular, a quadratic form
determines a unique linearized map $L_Q$ with $B_Q(x,y)=\Tr(yL_Q(x))$. The form is nondegenerate precisely when $L_Q$ is a permutation.
We use this representation to complete the square in Proposition~\ref{prop:quadratic-completion}.

Walsh transforms give the possible codeword weights. To count how often each weight occurs, we turn to the dual distance and the moment identities.

\subsection{Puncturing, dual distance, and weight moments}
\label{subsec:code-moments}
Let $\C$ be a ternary linear $[n,K,d]$ code, a $K$-dimensional subspace of $\F_3^n$ with minimum Hamming distance $d$. We write $\wt(c)$ and
$\supp(c)$ for the Hamming weight and support of $c$. The multiplicity of weight $i$ is $A_i=\#\{c\in\C:\wt(c)=i\}$. The Euclidean dual is
given by~\cite{MacWilliamsSloane1977,HuffmanPless2003}
\[\C^\perp=\left\{v\in\F_3^n:\sum_{i=1}^n v_ic_i=0\text{ for every }c\in\C\right\}.\]
For $I\subseteq\{1,\ldots,n\}$, the punctured code $\C|_I=\{c|_I:c\in\C\}$ retains the coordinates in $I$. Shortening to $I$ first restricts to words supported in $I$ and then retains those coordinates. The two operations satisfy
\[(\C|_I)^\perp =\{v|_I:v\in\C^\perp,\ \supp(v)\subseteq I\}.\]
Each nonzero word of this dual gives a dependence among the retained generator columns in its support. In particular, if every set of at
most four columns is independent, the dual distance is at least $5$~\cite{HuffmanPless2003,XiangTangDing2022}.

This bound also controls low-order weight moments. For a nonnegative integer $j$, put $(x)_j=x(x-1)\cdots(x-j+1)$, with $(x)_0=1$.
An orthogonal array $\operatorname{OA}(N,n,3,s)$ is an $N\times n$ array over $\F_3$ in which every vector of $\F_3^s$ occurs equally often in
each choice of $s$ columns. The common number $N/3^s$ is its index~\cite{HedayatSloaneStufken1999}.

\begin{lemma}[Factorial moments, orthogonal arrays, and the MacWilliams transform]
\label{lem:factorial-moments}~~\cite{Pless1963,HuffmanPless2003,MacWilliamsSloane1977,GrahamKnuthPatashnik1994,HedayatSloaneStufken1999}
Let $\C$ be a ternary linear $[n,K]$ code and let $d^\perp=d(\C^\perp)$.
\begin{enumerate}
\item[(i)] For every nonnegative integer $k$,
\[x^k=\sum_{\ell=0}^k S(k,\ell)(x)_\ell,\]
where $S(k,\ell)$ is a Stirling number of the second kind. In particular,
\begin{align*}
 x^0&=(x)_0,& x&=(x)_1,& x^2&=(x)_2+(x)_1,\\
 x^3&=(x)_3+3(x)_2+(x)_1,&&&
 x^4&=(x)_4+6(x)_3+7(x)_2+(x)_1.
\end{align*}
\item[(ii)] If $d^\perp\geq s+1$ for a nonnegative integer $s$, then, for $0\leq j\leq s$,
\[ \sum_{c\in\C}(\wt(c))_j=\sum_{i=0}^n A_i(i)_j=3^K(n)_j\left(\frac23\right)^j.\]
This is the factorial form of the Pless moment identities.
\item[(iii)] For every integer $0\leq s\leq n$ with $s<d^\perp$, the array of all codewords of $\C$ is an $\operatorname{OA}(3^K,n,3,s)$ of index $3^{K-s}$.
\item[(iv)] Let $A_j^\perp$ be the number of weight-$j$ words in $\C^\perp$. For $0\leq j,w\leq n$, define the ternary Krawtchouk polynomial
\[K_j(w;n)=\sum_{h=0}^j(-1)^h2^{j-h}\binom{w}{h}\binom{n-w}{j-h}.\]
The MacWilliams identities give $A_j^\perp=\frac{1}{|\C|}\sum_{w=0}^n A_w K_j(w;n)$.
By the binomial theorem, the generating function is $\sum_{j=0}^n K_j(w;n)z^j=(1+2z)^{n-w}(1-z)^w$.
In particular, $K_0(w;n)=1$ and $K_1(w;n)=2n-3w$. Differentiating the generating function and comparing coefficients gives
\[(j+1)K_{j+1}(w;n)=(2n-j-3w)K_j(w;n)-2(n-j+1)K_{j-1}(w;n),\qquad 1\leq j<n.\]
\end{enumerate}
\end{lemma}

Column independence explains both parts (ii) and (iii). For $j\leq n$ and $j<d^\perp$, projection onto any $j$ coordinates is
surjective, so each vector in $\F_3^j$ occurs $3^{K-j}$ times. This gives the orthogonal array in part (iii). To obtain the factorial moment,
count the $2^j$ patterns with every entry nonzero on each of the $(n)_j$ ordered choices of coordinates. Part (i) then converts the
factorial moments into ordinary moments.

In Section~\ref{sec:framework}, character orthogonality and \eqref{eq:weakly-regular-walsh} give the possible weights, and planarity
lets us apply Lemma~\ref{lem:factorial-moments}(ii) through order four. Once the distributions are known, part (iv) gives the exact dual
distances of the one- and two-layer codes.

\section{Codes from Trace-Layer Puncturing}
\label{sec:framework}

We now select graph coordinates by their trace values. The one-layer case introduces the weight calculation and the column-independence
argument. We then retain both nonzero layers and consider slices cut out by two trace conditions.

\subsection{One-layer puncturing, dual distance, and weight distribution}

Throughout the rest of the paper, we make the following assumptions:
\begin{equation}
 m\geq4\text{ is even},\qquad F(0)=0,\qquad F\text{ is planar and componentwise weakly regular}. \label{eq:main-assumptions}
\end{equation}
We use $q=3^m$ and $r=3^{m/2}=\sqrt q$ throughout. Fix $t\in\F_q^*$ and define the affine trace hyperplane
\[H_t=\{x\in\F_q:\Tr(tx)=1\}.\]
The nonzero trace functional has fibers of size $q/3$, so $|H_t|=q/3$.

\begin{definition}\label{def:code}
The trace-hyperplane punctured code associated with $F$ is
\[\C_{F,t}=\left\{c(a,b)=\bigl(\Tr(ax+bF(x))\bigr)_{x\in H_t}:a,b\in\F_q\right\}.\]
\end{definition}

On $H_t$, the constant function $1$ is equal to $x\mapsto\Tr(tx)$. Thus the code in Definition~\ref{def:code} is the restriction to $H_t$ of the extended planar-function graph code
\[\left\{\bigl(c+\Tr(ax+bF(x))\bigr)_{x\in\F_q}:a,b\in\F_q,\ c\in\F_3\right\}.\]

For $a,b\in\F_q$, put
\[N(a,b)=\#\{x\in H_t:\Tr(ax+bF(x))=0\}.\]
Then
\[\wt(c(a,b))=\frac{q}{3}-N(a,b).\]

\begin{proposition}\label{prop:possible-weights}
Let $r=3^{m/2}=\sqrt q$. Every nonzero weight of $\C_{F,t}$ belongs to
\[\left\{\frac{2q}{9}+j\frac{r}{3}:-2\leq j\leq2\right\}\cup\left\{\frac{q}{3}\right\}.\]
Moreover, $c(0,0)$ is the zero word, $c(t,0)$ and $c(2t,0)$ have weight $q/3$, and $c(a,0)$ has weight $2q/9$ for $a\notin\F_3t$.
\end{proposition}

\begin{proof}
We consider separately the cases $b=0$ and $b\ne0$.

For $b=0$, the number of zero coordinates is
\begin{align*}
 N(a,0)=\frac{1}{9}\sum_{x\in\F_q}\sum_{u,v\in\F_3}\zetaT^{v(\Tr(tx)-1)}\zetaT^{u\Tr(ax)}
 =\frac{1}{9}\sum_{u,v\in\F_3}\zetaT^{-v}\sum_{x\in\F_q}\zetaT^{\Tr((ua+vt)x)}.
\end{align*}
If $a=0$, then $\Tr(ax)=0$ for every $x$, so $N(0,0)=|H_t|=q/3$ and $c(0,0)$ is the zero word.  If $a=\lambda t$ for
$\lambda\in\F_3^*$, then $\Tr(ax)=\lambda$ on $H_t$, so $N(a,0)=0$ and $\wt(c(a,0))=q/3$. Finally, if $a\notin\F_3t$,
the linear forms $x\mapsto\Tr(ax)$ and $x\mapsto\Tr(tx)$ are linearly independent over $\F_3$. Thus $ua+vt=0$ only for $(u,v)=(0,0)$, and
additive-character orthogonality gives
\[N(a,0)=\frac{1}{9}\sum_{u,v\in\F_3}\zetaT^{-v}\sum_{x\in\F_q}\zetaT^{\Tr((ua+vt)x)}=\frac{1}{9}\sum_{u,v\in\F_3}\zetaT^{-v}
   \begin{cases}
    q,&(u,v)=(0,0),\\
    0,&(u,v)\ne(0,0),
   \end{cases}=\frac q9.\]
Consequently, $\wt(c(a,0))=q/3-N(a,0)=2q/9$ in this case.

Now let $b\ne0$. Character orthogonality for the conditions $\Tr(tx)=1$ and $\Tr(ax+bF(x))=0$ gives
\begin{align*}
 N(a,b)&=\frac{1}{9}\sum_{x\in\F_q}\sum_{u,v\in\F_3}\zetaT^{v(\Tr(tx)-1)}\zetaT^{u(f_b(x)+\Tr(ax))}
 =\frac{1}{9}\sum_{u,v\in\F_3}\zetaT^{-v}\sum_{x\in\F_q}\zetaT^{u f_b(x)+\Tr((ua+vt)x)}.
\end{align*}
For $u=0$, the inner sum is
\[\sum_{x\in\F_q}\zetaT^{\Tr(vtx)}=\begin{cases}q,&v=0,\\0,&v\ne0,\end{cases}\]
since $t\ne0$. Therefore the $u=0$ terms contribute $q/9$ to $N(a,b)$. For $u\in\F_3^*$, put $z=u^{-1}v$, so that $v=uz$. The inner sum then becomes
\[\sum_{x\in\F_q} \zetaT^{u f_b(x)+\Tr((ua+vt)x)} =\sum_{x\in\F_q}
   \zetaT^{u(f_b(x)+\Tr((a+zt)x))}=\sigma_u\bigl(W_b(-a-zt)\bigr)=\epsilon_b r\zetaT^{u f_b^*(-a-zt)},\]
Here $\sigma_u$ is the Galois automorphism $\zetaT\mapsto\zetaT^u$. The last equality follows from~\eqref{eq:weakly-regular-walsh}.
Including the trace factor $\zetaT^{-v}=\zetaT^{-uz}$, we obtain the following contribution to $N(a,b)$ from $u\ne0$
\[\frac{\epsilon_b r}{9}\sum_{u\in\F_3^*}\sum_{z\in\F_3}\zetaT^{u(f_b^*(-a-zt)-z)}.\]
Define
\[h_{a,b}(z)=f_b^*(-a-zt)-z,\qquad Z(a,b)=\#\{z\in\F_3:h_{a,b}(z)=0\}.\]
For each $y\in\F_3$, orthogonality gives
\[\sum_{u\in\F_3^*}\zetaT^{uy}=\begin{cases}2,&y=0,\\-1,&y\ne0,\end{cases}=3\mathbf{1}_{\{y=0\}}-1.\]
Applying this with $y=h_{a,b}(z)$ and summing over all three values of $z$ yields
\[\sum_{u\in\F_3^*}\sum_{z\in\F_3}\zetaT^{u h_{a,b}(z)}=3Z(a,b)-3=3\bigl(Z(a,b)-1\bigr).\]
Consequently, the zero-coordinate count and the weight are
\begin{align*}
 N(a,b)
 &=\frac q9+\frac{\epsilon_b r}{9}\,3\bigl(Z(a,b)-1\bigr)=\frac q9+\frac{\epsilon_b r}{3}\bigl(Z(a,b)-1\bigr),\\
 \wt(c(a,b)) &=\frac q3-N(a,b) =\frac{2q}{9}-\frac{\epsilon_b r}{3}\bigl(Z(a,b)-1\bigr).
\end{align*}
Since $Z(a,b)\in\{0,1,2,3\}$ and $\epsilon_b\in\{1,-1\}$,
\[-\epsilon_b\bigl(Z(a,b)-1\bigr)\in\{-2,-1,0,1,2\}.\]
Thus for $b\ne0$, the weight belongs to
\[\left\{\frac{2q}{9}+j\frac r3:-2\le j\le2\right\}.\]
Together with the three cases for $b=0$, this proves the proposition.
\end{proof}

\begin{corollary}\label{cor:dimension}
The code $\C_{F,t}$ has dimension $2m$.
\end{corollary}
\begin{proof}
For $b\ne0$, the weight formula in the proof of Proposition~\ref{prop:possible-weights}
gives
\[\wt(c(a,b))\geq\frac{2q}{9}-\frac{2r}{3}=\frac{2r(r-3)}{9}>0,\]
since $r\geq9$. For $b=0$, the classification in the same proposition
shows that only $a=0$ gives the zero word. Thus the evaluation map has
trivial kernel and $|\C_{F,t}|=q^2=3^{2m}$.
\end{proof}

To determine the weight multiplicities, we first need a lower bound on the dual distance.
\begin{theorem}\label{thm:dual-distance}
The dual code of $\C_{F,t}$ has minimum distance
\[d(\C_{F,t}^{\perp})\geq5.\]
\end{theorem}
\begin{proof}
Choose an $\F_3$-basis of $\F_q$. Up to one redundant row, a generator-matrix column indexed by $x\in H_t$ can be represented as
\[P_x=(1,x,F(x))^{\mathsf T}.\]
The first entry comes from the constant trace row on $H_t$. The other two blocks give the $m$ coordinates of $x$ and $F(x)$, respectively.
The leading $1$ makes every column nonzero, so a dual word of weight at most four would give a dependence among two, three, or four
distinct columns. We consider these possibilities in order.

A dependence of two columns has the form $P_x=\lambda P_y$. The first coordinates give $\lambda=1$, and the second block then gives $x=y$.
In a minimal dependence of three columns, the coefficients belong to $\{1,-1\}$. They sum to zero by the first row and hence are all equal.
After scaling, the relation is $P_x+P_y+P_z=0$. Put $y=x+h$. Then $z=-x-y=x-h$, with $h\ne0$. The last block gives
\[F(x+h)-F(x)=F(x)-F(x-h),\]
or $D_hF(x)=D_hF(x-h)$, contradicting the injectivity of $D_hF$.

In a minimal dependence of four columns, all coefficients are again nonzero. Four elements of $\{1,-1\}$ sum to zero in $\F_3$ only when two are $1$ and two are $-1$. Thus, after relabeling,
\[P_x+P_y-P_z-P_w=0.\]
Writing $z=x+h$ and using $x+y=z+w$, we have $w=y-h$. The last block gives
\[F(x+h)-F(x)=F(y)-F(y-h)=D_hF(y-h),\]
so planarity yields $x=y-h$, which makes two of the four indices equal. This is a contradiction. Hence no nonzero dual word has weight below five, proving $d(\C_{F,t}^{\perp})\geq5$.
\end{proof}

\begin{proposition}[An explicit five-column certificate]\label{prop:exact-five}
Assume in addition that $F$ is a Dembowski--Ostrom polynomial. If there are $u,v\in\F_q^*$ such that
\begin{equation}
 \Tr(tu)=\Tr(tv)=0,\qquad v\neq\pm u,\qquad F(u)+F(v)=0,\label{eq:five-criterion}
\end{equation}
then, for every $x\in H_t$, the five distinct columns indexed by $x+u,x-u,x+v,x-v,x$ are linearly dependent. In particular,
$d(\C_{F,t}^{\perp})=5$.
\end{proposition}
\begin{proof}
For a Dembowski--Ostrom polynomial, the polar form is bilinear and
\[F(x+h)=F(x)+F(h)+B_F(x,h).\]
Under~\eqref{eq:five-criterion}, for every $x\in H_t$ the five indices $x+u,x-u,x+v,x-v,x$ remain in $H_t$ because both $u$ and $v$ lie in the
kernel of $x\mapsto\Tr(tx)$. They are distinct: equality of two shifted indices would force $u=0$, $v=0$, or $v=\pm u$.  The first two coordinate blocks in the following relation vanish because $4-1=3=0$ in $\F_3$ and the four shifts add to zero. For the last block, bilinearity gives
\begin{align*}
 F(x+u)+F(x-u)&=2F(x)+2F(u),\\
 F(x+v)+F(x-v)&=2F(x)+2F(v).
\end{align*}
Here $F(-u)=F(u)$ for every Dembowski--Ostrom polynomial. Hence $F(u)+F(v)=0$ gives
\begin{equation}
 P_{x+u}+P_{x-u}+P_{x+v}+P_{x-v}-P_x=0.
 \label{eq:five-column-relation}
\end{equation}
Thus the dual contains a word of weight $5$, and Theorem~\ref{thm:dual-distance} gives equality.
\end{proof}
The dual-distance bound gives the factorial moments used in the main result.
\begin{theorem}\label{thm:main}
Let~\eqref{eq:main-assumptions} hold and put $r=3^{m/2}$. Then $\C_{F,t}$ is a six-weight ternary code with parameters
\[\left[\frac{q}{3},\ 2m,\ \frac{2q}{9}-\frac{2r}{3}\right].\]
Its weight distribution is given in Table~\ref{tab:weight-distribution}, and its dual has minimum distance $5$.
\end{theorem}

\begin{table}[!t]
\centering
\caption{Weight distribution of $\C_{F,t}$, where $r=3^{m/2}$ and $q=r^2$.}
\label{tab:weight-distribution}
\begin{tabular}{cc}
\toprule
Weight $w$ & Multiplicity $A_w$\\
\midrule
$0$ & $1$\\[1mm]
$\displaystyle \frac{2q}{9}-\frac{2r}{3}$
& $\displaystyle \frac{r^2(r^2+2r-3)}{54}$\\[2mm]
$\displaystyle \frac{2q}{9}-\frac{r}{3}$
& $\displaystyle \frac{r^2(7r^2-2r-3)}{27}$\\[2mm]
$\displaystyle \frac{2q}{9}$
& $\displaystyle \frac{4r^4+3r^2-27}{9}$\\[2mm]
$\displaystyle \frac{2q}{9}+\frac{r}{3}$
& $\displaystyle \frac{r^2(7r^2+2r-3)}{27}$\\[2mm]
$\displaystyle \frac{2q}{9}+\frac{2r}{3}$
& $\displaystyle \frac{r^2(r^2-2r-3)}{54}$\\[2mm]
$\displaystyle \frac{q}{3}$ & $2$\\
\bottomrule
\end{tabular}
\end{table}

\begin{proof}
The length is $|H_t|=q/3$, and Corollary~\ref{cor:dimension} gives the dimension. Proposition~\ref{prop:possible-weights} leaves five
multiplicities to determine, at the weights
\[w_j=\frac{2q}{9}+j\frac{r}{3},\qquad -2\leq j\leq2.\]
Write $X_j=A_{w_j}$. The zero word and the two nonzero constant words account for the weights $0$ and $q/3$. Theorem~\ref{thm:dual-distance} and Lemma~\ref{lem:factorial-moments}(ii) apply for $0\leq\ell\leq4$. Put $n=q/3$ and $P_\ell=\sum_{j=-2}^{2}X_j(w_j)_\ell$. Removing the zero word and the two words of weight $n$ from the factorial moments gives
\[\begin{gathered}
  \delta_{\ell,0}+P_\ell+2(n)_\ell=q^2(n)_\ell\left(\frac23\right)^\ell,\quad 0\leq\ell\leq4, \ P_\ell=
  \begin{cases}
   q^2-3,&\ell=0,\\
   \left(q^2\left(\frac23\right)^\ell-2\right)(n)_\ell,
      &1\leq\ell\leq4.
  \end{cases}
 \end{gathered}
\]
Define the ordinary moments
\[R_k=\sum_{j=-2}^{2}X_jw_j^k,\qquad 0\leq k\leq4.\]
Applying Lemma~\ref{lem:factorial-moments}(i) and summing against $X_j$ gives
\begin{align*}
 R_0&=P_0, & R_1&=P_1,\\
 R_2&=P_2+P_1, & R_3&=P_3+3P_2+P_1,\\
 R_4&=P_4+6P_3+7P_2+P_1.
\end{align*}
Substituting $n=q/3$ and $q=r^2$ gives
\begin{align*}
 R_0&=r^4-3, \
 R_1=\frac{2r^6}{9}-\frac{2r^2}{3},\
 R_2=\frac{4r^8}{81}+\frac{2r^6}{27}-\frac{2r^4}{9},\\
 R_3&=\frac{8r^{10}}{729}+\frac{4r^8}{81}-\frac{8r^6}{81},
 R_4=\frac{16r^{12}}{6561}+\frac{16r^{10}}{729}
      -\frac{22r^8}{729}-\frac{2r^6}{81}.
\end{align*}

Now set
\[\alpha=\frac{2q}{9}=\frac{2r^2}{9},\qquad \beta=\frac r3,\qquad w_j=\alpha+\beta j,\]
and define the centered moments
\[M_s=\sum_{j=-2}^{2}X_jj^s,\qquad 0\leq s\leq4.\]
Since $j=(w_j-\alpha)/\beta$, expanding its $s$th power gives
\[M_s=\frac{1}{\beta^s}\sum_{k=0}^{s}\binom{s}{k}(-\alpha)^{s-k}R_k,\qquad 0\leq s\leq4.\]
Substituting the values of $R_k$, in increasing order of $s$, gives
\begin{align*}
 M_0=r^4-3, \ M_1=0,\ M_2=\frac23(r^4-r^2), \ M_3=-\frac49r^3,\ M_4=\frac{10}{9}r^4-2r^2.
\end{align*}
To recover the $X_j$, introduce the even and odd sums
\[S_2=X_{-2}+X_2,\quad D_2=X_2-X_{-2},\quad S_1=X_{-1}+X_1,\quad D_1=X_1-X_{-1}.\]
The centered moments satisfy
\begin{align*}
 M_2=4S_2+S_1, \ M_4=16S_2+S_1,\ M_1=2D_2+D_1, \ M_3=8D_2+D_1.
\end{align*}
Solving these two $2\times2$ systems gives
\[S_2=\frac{M_4-M_2}{12},\quad S_1=\frac{4M_2-M_4}{3},\quad D_2=\frac{M_3-M_1}{6},\quad D_1=\frac{4M_1-M_3}{3}.\]
Therefore,
\begin{align*}
 X_{-2}=\frac{S_2-D_2}{2},\ X_2=\frac{S_2+D_2}{2},\ X_{-1}=\frac{S_1-D_1}{2},\ X_1=\frac{S_1+D_1}{2},\ X_0=M_0-S_1-S_2.
\end{align*}
Substituting the centered moments gives
\begin{align*}
 X_{-2}&=\frac{r^2(r^2+2r-3)}{54},\ X_2=\frac{r^2(r^2-2r-3)}{54},\ X_{-1}=\frac{r^2(7r^2-2r-3)}{27}, \\
 X_1&=\frac{r^2(7r^2+2r-3)}{27},\ X_0=\frac{4r^4+3r^2-27}{9}.
\end{align*}
These are exactly the five multiplicities in Table~\ref{tab:weight-distribution}.

Since $m\geq4$ is even, $r\geq9$, and all five displayed expressions are positive. Also,
\[\frac q3-w_2=\frac{r(r-6)}9>0,\]
so $q/3$ is distinct from the five weights $w_j$. Therefore all six listed nonzero weights occur, and the minimum nonzero weight is
$w_{-2}=2q/9-2r/3$.

To determine the exact dual distance, apply the MacWilliams formula in Lemma~\ref{lem:factorial-moments}(iv) with $j=5$, $n=q/3$, and code size
$q^2$. At each of the five weights $w_i$, we have $2n-3w_i=-ri$. The Krawtchouk recurrence in the lemma then expresses $K_5(w_i;n)$ as a
polynomial in $i$ of degree five. Its weighted sum uses the centered moments above and the additional moment
\[ M_5=\sum_{i=-2}^2X_i i^5=5M_3-4M_1=-\frac{20r^3}{9},\]
because $i^5=5i^3-4i$ for $i\in\{-2,-1,0,1,2\}$. Substitution gives
\[\sum_{i=-2}^2X_iK_5(w_i;n)=\frac{r^2(r^2-9)(2r^4-21r^2+36)}{162}.\]
The zero word contributes $K_5(0;n)=32\binom n5$, and the two constant words contribute $2K_5(n;n)=-2\binom n5$. Hence
\begin{align*}
 A_5^\perp=\frac1{q^2}\left[ 30\binom n5+\frac{r^2(r^2-9)(2r^4-21r^2+36)}{162}\right]=\frac{r^2(r-3)^2(r+3)^2}{972}>0.
\end{align*}
Together with Theorem~\ref{thm:dual-distance}, this proves that the dual distance is exactly $5$.
\end{proof}

\subsection{Puncturing on the two nonzero trace layers}

We now keep both nonzero trace layers. The evaluation code then needs a separate constant parameter. For $\delta\in\F_3$, put
\[H_{t,\delta}=\{x\in\F_q:\Tr(tx)=\delta\},\qquad H_{t,1}=H_t.\]
Each layer has $q/3$ elements. Define
\[D_t^{\times}=\{x\in\F_q:\Tr(tx)\neq0\}=H_{t,1}\cup H_{t,2},\qquad |D_t^{\times}|=\frac{2q}{3}.\]
Since the constant function is no longer represented by a single linear trace on $D_t^{\times}$, we use the extended graph code
\begin{equation}
 \widehat{\C}_{F,t}^{\times}=\left\{\widehat c(c,a,b)=\bigl(c+\Tr(ax+bF(x))\bigr)_{x\in D_t^{\times}}:c\in\F_3,\ a,b\in\F_q\right\}.
 \label{eq:nonzero-trace-code}
\end{equation}
\begin{proposition}\label{prop:nonzero-trace-weights}
For $b\neq0$, put
\[Z^{\times}(c,a,b)=\#\left\{(z,\delta)\in\F_3\times\F_3^*:f_b^*(-a-zt)+c-z\delta=0\right\}.\]
Then $0\leq Z^{\times}(c,a,b)\leq4$, and
\[\wt\bigl(\widehat c(c,a,b)\bigr)=\frac{4q}{9}-\frac{\epsilon_b r}{3}\bigl(Z^{\times}(c,a,b)-2\bigr).\]
For $b=0$, the nonzero weights are $q/3$, $4q/9$, and $2q/3$. More precisely, besides the zero word there are four words of weight $q/3$,
$3(q-3)$ words of weight $4q/9$, and four words of weight $2q/3$.
\end{proposition}
\begin{proof}
Let
\[N^{\times}(c,a,b)=\#\{x\in D_t^{\times}:c+\Tr(ax+bF(x))=0\}.\]
Since $|D_t^{\times}|=2q/3$, we have
\[\wt\bigl(\widehat c(c,a,b)\bigr)=\frac{2q}{3}-N^{\times}(c,a,b).\]
We first consider $b\ne0$. Character orthogonality for the conditions $\Tr(tx)=\delta\in\F_3^*$ and $c+\Tr(ax+bF(x))=0$ gives
\begin{align*}
 N^{\times}(c,a,b)
 =\frac1{9}\sum_{x\in\F_q}\sum_{\substack{u,v\in\F_3\\\delta\in\F_3^*}}
   \zetaT^{v(\Tr(tx)-\delta)}\zetaT^{u(c+f_b(x)+\Tr(ax))}
 =\frac1{9}\sum_{\substack{u,v\in\F_3\\\delta\in\F_3^*}}
   \zetaT^{uc-v\delta}\sum_{x\in\F_q}\zetaT^{u f_b(x)+\Tr((ua+vt)x)}.
\end{align*}
For $u=0$, additive-character orthogonality gives
\[\sum_{x\in\F_q}\zetaT^{\Tr(vtx)} =\begin{cases} q,&v=0,\\ 0,&v\ne0. \end{cases}\]
Thus only $v=0$ contributes, and summing over the two values of $\delta\in\F_3^*$ gives $2q/9$ to $N^{\times}(c,a,b)$.

For $u\in\F_3^*$, set $z=u^{-1}v$, so $v=uz$. The inner field sum is
\begin{align*}
 \sum_{x\in\F_q}\zetaT^{u f_b(x)+\Tr((ua+vt)x)}\quad=\sum_{x\in\F_q}\zetaT^{u(f_b(x)+\Tr((a+zt)x))}\quad=\sigma_u\bigl(W_b(-a-zt)\bigr)
 \quad=\epsilon_b r\zetaT^{u f_b^*(-a-zt)},
\end{align*}
where $\sigma_u$ is the automorphism $\zetaT\mapsto\zetaT^u$ and the last equality follows from~\eqref{eq:weakly-regular-walsh}. Including the
remaining character factor gives the phase
\[\zetaT^{uc-v\delta}\zetaT^{u f_b^*(-a-zt)}=\zetaT^{u(f_b^*(-a-zt)+c-z\delta)}.\]
Consequently, the terms with $u\ne0$ contribute
\[\frac{\epsilon_b r}{9}\sum_{\substack{z\in\F_3\\\delta\in\F_3^*}}\sum_{u\in\F_3^*}\zetaT^{u(f_b^*(-a-zt)+c-z\delta)}.\]
For $y\in\F_3$, character orthogonality gives
\[\sum_{u\in\F_3^*}\zetaT^{uy}=\begin{cases}2,&y=0,\\-1,&y\ne0,\end{cases}=3\mathbf 1_{\{y=0\}}-1.\]
Applying this to the six pairs $(z,\delta)$ yields
\[ \sum_{\substack{z\in\F_3\\\delta\in\F_3^*}}\sum_{u\in\F_3^*}\zetaT^{u(f_b^*(-a-zt)+c-z\delta)}=3Z^{\times}(c,a,b)-6
=3\bigl(Z^{\times}(c,a,b)-2\bigr).\]
Therefore
\begin{align*}
 N^{\times}(c,a,b)&=\frac{2q}{9}
   +\frac{\epsilon_b r}{9}\,3\bigl(Z^{\times}(c,a,b)-2\bigr)=\frac{2q}{9}+\frac{\epsilon_b r}{3}\bigl(Z^{\times}(c,a,b)-2\bigr),\\
 \wt\bigl(\widehat c(c,a,b)\bigr)
 &=\frac{2q}{3}-N^{\times}(c,a,b)=\frac{4q}{9}-\frac{\epsilon_b r}{3}\bigl(Z^{\times}(c,a,b)-2\bigr).
\end{align*}
To bound $Z^{\times}(c,a,b)$, first take $z=0$. The equation $f_b^*(-a)+c=0$ is independent of $\delta$, so this contributes either zero
or two pairs. For each of the two nonzero values of $z$, the equation $z\delta=f_b^*(-a-zt)+c$ has at most one solution $\delta\in\F_3^*$. Hence
\[0\leq Z^{\times}(c,a,b)\leq2+1+1=4.\]

Now suppose $b=0$. Write $a=\lambda t$ when $a\in\F_3t$, with $\lambda\in\F_3$. On the layer $\Tr(tx)=\delta$, the word has the constant
value $c+\lambda\delta$. Since each of the two layers has $q/3$ positions,
\[\wt\bigl(\widehat c(c,\lambda t,0)\bigr)=\frac q3\left(\mathbf 1_{\{c+\lambda\ne0\}}+\mathbf 1_{\{c-\lambda\ne0\}}\right).\]
If $\lambda=0$, this gives one zero word (for $c=0$) and two words of weight $2q/3$. If $\lambda\in\F_3^*$, then $c=0$ gives weight $2q/3$, while $c=\lambda$ and $c=-\lambda$ each give weight $q/3$. Thus the cases $a\in\F_3t$ contribute one zero word, four words of weight $q/3$, and four words of weight $2q/3$.

Finally, suppose $a\notin\F_3t$. The linear map
\[x\longmapsto\bigl(\Tr(tx),\Tr(ax)\bigr)\]
has rank $2$, so every pair in $\F_3^2$ has exactly $q/9$ preimages. For each fixed $c$ and each $\delta\in\F_3^*$, exactly $q/9$ elements on the layer $\Tr(tx)=\delta$ satisfy $c+\Tr(ax)=0$. Therefore
\begin{align*}
 N^{\times}(c,a,0)=2\frac q9=\frac{2q}{9},\ \wt\bigl(\widehat c(c,a,0)\bigr)=\frac{2q}{3}-\frac{2q}{9}=\frac{4q}{9}.
\end{align*}
There are $3(q-3)$ choices of $(c,a)$ in this case.

To check injectivity, first take $b\ne0$. The weight formula and $Z^{\times}\leq4$ give
\[\wt\bigl(\widehat c(c,a,b)\bigr)\geq\frac{4q}{9}-\frac{2r}{3}=\frac{2r(2r-3)}{9}>0,\]
since $q=r^2$ and $r\geq9$. When $b=0$, the case analysis above shows that the zero word requires $(c,a)=(0,0)$. Thus only $(c,a,b)=(0,0,0)$
maps to zero, and the evaluation map is injective.
\end{proof}

\begin{theorem}\label{thm:nonzero-trace-main}
Let~\eqref{eq:main-assumptions} hold and put $r=3^{m/2}$. Then $\widehat{\C}_{F,t}^{\times}$ is a seven-weight ternary code with parameters
\[\left[\frac{2q}{3},\ 2m+1,\ \frac q3\right].\]
Its weight distribution is given in Table~\ref{tab:nonzero-trace-distribution}, and $d\left((\widehat{\C}_{F,t}^{\times})^\perp\right)=5$.
If $F$ is Dembowski--Ostrom and~\eqref{eq:five-criterion} holds, the five-column relation~\eqref{eq:five-column-relation} gives an explicit
weight-five dual word centered at every selected coordinate.
\end{theorem}

\begin{table}[!t]
\centering
\caption{Weight distribution of $\widehat{\C}_{F,t}^{\times}$.}
\label{tab:nonzero-trace-distribution}
\begin{tabular}{cc}
\toprule
Weight $w$ & Multiplicity $A_w$\\
\midrule
$0$ & $1$\\[1mm]
$\displaystyle \frac q3$ & $4$\\[2mm]
$\displaystyle \frac{4q}{9}-\frac{2r}{3}$
& $\displaystyle \frac{r^2(3r^2+2r-3)}9$\\[2mm]
$\displaystyle \frac{4q}{9}-\frac r3$
& $\displaystyle \frac{2r^2(3r^2-2r-3)}9$\\[2mm]
$\displaystyle \frac{4q}{9}$
& $\displaystyle r^4+2r^2-9$\\[2mm]
$\displaystyle \frac{4q}{9}+\frac r3$
& $\displaystyle \frac{2r^2(3r^2+2r-3)}9$\\[2mm]
$\displaystyle \frac{4q}{9}+\frac{2r}{3}$
& $\displaystyle \frac{r^2(3r^2-2r-3)}9$\\[2mm]
$\displaystyle \frac{2q}{3}$ & $4$\\
\bottomrule
\end{tabular}
\end{table}

\begin{proof}
The length is $|D_t^{\times}|=2q/3$. The evaluation map is injective by Proposition~\ref{prop:nonzero-trace-weights}, so the dimension is
$2m+1$. The generator columns again have the form $P_x=(1,x,F(x))^{\mathsf T}$. They lie in the full planar graph, so the
column-independence argument of Theorem~\ref{thm:dual-distance} gives
\[d\left((\widehat{\C}_{F,t}^{\times})^\perp\right)\geq5.\]
If $F$ is Dembowski--Ostrom and~\eqref{eq:five-criterion} holds, adding $u$ or $v$ preserves both nonzero trace layers, and the five-column relation~\eqref{eq:five-column-relation} gives equality.

By Proposition~\ref{prop:nonzero-trace-weights}, we need the multiplicities at the five weights
\[\widehat w_j=\frac{4q}{9}+j\frac r3,\qquad -2\leq j\leq2,\]
Write $Y_j=A_{\widehat w_j}$. The same proposition accounts for the remaining words. There is one zero word, four words of weight $q/3$,
and four of weight $2q/3$.

Put $n=2q/3$ and
\[\widehat P_\ell=\sum_{j=-2}^{2}Y_j(\widehat w_j)_\ell,\qquad 0\leq\ell\leq4.\]
The dual-distance bound just proved and Lemma~\ref{lem:factorial-moments}(ii) give
\[\delta_{\ell,0}+\widehat P_\ell+4\left(\frac n2\right)_\ell+4(n)_\ell=3q^2(n)_\ell\left(\frac23\right)^\ell,\qquad 0\leq\ell\leq4.\]
Thus
\[\widehat P_\ell=\begin{cases}
  3q^2-9,&\ell=0,\\[1mm]
  3q^2(n)_\ell\left(\dfrac23\right)^\ell
  -4\left(\dfrac n2\right)_\ell-4(n)_\ell,
  &1\leq\ell\leq4.
\end{cases}\]

Define the ordinary moments
\[\widehat R_k=\sum_{j=-2}^{2}Y_j\widehat w_j^{k},\qquad 0\leq k\leq4.\]
Applying Lemma~\ref{lem:factorial-moments}(i) and summing against $Y_j$ gives
\begin{align*}
 \widehat R_0=\widehat P_0,\
 \widehat R_1=\widehat P_1,\
 \widehat R_2=\widehat P_2+\widehat P_1,\
 \widehat R_3=\widehat P_3+3\widehat P_2+\widehat P_1,\
 \widehat R_4=\widehat P_4+6\widehat P_3+7\widehat P_2+\widehat P_1.
\end{align*}
Substituting $n=2q/3$ and $q=r^2$ gives
\begin{align*}
 &\widehat R_0=3r^4-9,\
 \widehat R_1=\frac{4r^6}{3}-4r^2,\
 \widehat R_2=\frac{16r^8}{27}+\frac{4r^6}{9}-\frac{20r^4}{9},\\
 &\widehat R_3=\frac{64r^{10}}{243}+\frac{16r^8}{27}
                 -\frac{40r^6}{27},\
 \widehat R_4=\frac{256r^{12}}{2187}+\frac{128r^{10}}{243}
               -\frac{220r^8}{243}-\frac{4r^6}{27}.
\end{align*}

Now set
\[\widehat\alpha=\frac{4q}{9}=\frac{4r^2}{9},\qquad \beta=\frac r3,\qquad \widehat w_j=\widehat\alpha+\beta j,\]
and define the centered moments
\[\widehat M_s=\sum_{j=-2}^{2}Y_jj^s,\qquad 0\leq s\leq4.\]
Since $j=(\widehat w_j-\widehat\alpha)/\beta$, binomial expansion yields
\[\widehat M_s=\frac1{\beta^s}\sum_{k=0}^{s}\binom{s}{k}(-\widehat\alpha)^{s-k}\widehat R_k,\qquad 0\leq s\leq4.\]
Substituting the displayed values of $\widehat R_k$ gives
\begin{align*}
 \widehat M_0=3r^4-9,\
 \widehat M_1=0,\
 \widehat M_2=4r^4-4r^2,\
 \widehat M_3=-\frac83r^3,\
 \widehat M_4=12r^4-12r^2.
\end{align*}

To recover the $Y_j$, introduce the even and odd sums
\[\widehat S_2=Y_{-2}+Y_2,\quad\widehat D_2=Y_2-Y_{-2},\qquad\widehat S_1=Y_{-1}+Y_1,\quad\widehat D_1=Y_1-Y_{-1}.\]
The centered moments satisfy
\begin{align*}
 \widehat M_2=4\widehat S_2+\widehat S_1,\
 \widehat M_4=16\widehat S_2+\widehat S_1,\
 \widehat M_1=2\widehat D_2+\widehat D_1,\
 \widehat M_3=8\widehat D_2+\widehat D_1.
\end{align*}
Solving these two $2\times2$ systems gives
\begin{align*}
 \widehat S_2=\frac{\widehat M_4-\widehat M_2}{12},\
 \widehat S_1=\frac{4\widehat M_2-\widehat M_4}{3},\
 \widehat D_2=\frac{\widehat M_3-\widehat M_1}{6},\
 \widehat D_1=\frac{4\widehat M_1-\widehat M_3}{3}.
\end{align*}
Therefore
\begin{align*}
 Y_{-2}=\frac{\widehat S_2-\widehat D_2}{2},\
 Y_2=\frac{\widehat S_2+\widehat D_2}{2},\
 Y_{-1}=\frac{\widehat S_1-\widehat D_1}{2},
 Y_1=\frac{\widehat S_1+\widehat D_1}{2},\
 Y_0=\widehat M_0-\widehat S_1-\widehat S_2.
\end{align*}
Substitution yields
\begin{align*}
 &Y_{-2}=\frac{r^2(3r^2+2r-3)}9,\
 Y_2=\frac{r^2(3r^2-2r-3)}9,\
 Y_{-1}=\frac{2r^2(3r^2-2r-3)}9,\\
 &Y_1=\frac{2r^2(3r^2+2r-3)}9,\
 Y_0=r^4+2r^2-9.
\end{align*}
These are the five multiplicities in Table~\ref{tab:nonzero-trace-distribution}. They are positive for $r\geq9$. Moreover,
\[\widehat w_{-2}-\frac q3=\frac q9-\frac{2r}{3}=\frac{r(r-6)}9>0.\]
Hence the four words of weight $q/3$ have the minimum nonzero weight.

To prove equality in the dual-distance bound, apply Lemma~\ref{lem:factorial-moments}(iv) with $j=5$, $n=2q/3$, and code size
$3q^2$. At $\widehat w_i=4q/9+ir/3$, we again have $2n-3\widehat w_i=-ri$. Combining the Krawtchouk recurrence with the
centered moments gives
\[\widehat M_5=\sum_{i=-2}^2Y_i i^5=5\widehat M_3-4\widehat M_1=-\frac{40r^3}{3},\qquad
 \sum_{i=-2}^2Y_iK_5(\widehat w_i;n)=\frac{r^2(4r^6-69r^4+261r^2-324)}{27}.\]
The remaining words have weights $0,n/2,n$ and multiplicities $1,4,4$. At $w=n/2$, the generating function in the lemma reduces to
$(1+2z)^{n/2}(1-z)^{n/2}=(1+z-2z^2)^{n/2}$. Its coefficient of $z^5$ gives
\begin{align*}
 K_5(n/2;n)=\binom{n/2}{5}-8\binom{n/2}{4}+12\binom{n/2}{3}=\frac{n(n-2)(n-4)(n^2-94n+1488)}{3840}.
\end{align*}
It follows that
\begin{align*}
 \widehat A_5^\perp
 =\frac1{3q^2}\left[28\binom n5+4K_5(n/2;n)+\frac{r^2(4r^6-69r^4+261r^2-324)}{27}\right]=\frac{r^2(r-3)(r+3)(5r^2-9)}{486}>0.
\end{align*}
Thus the dual distance is $5$, as claimed.
\end{proof}

\subsection{Codimension-two trace slices}
\label{subsec:codim-two}

We next impose two independent trace conditions. The dual-distance bound still follows from column independence. The weight calculation
now uses the dual phase on a two-dimensional affine subspace.

Throughout this subsection, assume~\eqref{eq:main-assumptions} and write $r=3^{m/2}$. Let $t_1,t_2\in\F_q$ be linearly independent over $\F_3$,
and define
\[H_{t_1,t_2}^{(1,0)}=\{x\in\F_q:\Tr(t_1x)=1,\ \Tr(t_2x)=0\}.\]
This set has $q/9$ elements. Consider the punctured code
\begin{equation}
 \C_{F;t_1,t_2}^{(1,0)}=\left\{c^{(2)}(a,b)=\bigl(\Tr(ax+bF(x))\bigr)_{x\in H_{t_1,t_2}^{(1,0)}}:a,b\in\F_q\right\}.\label{eq:codim-two-code}
\end{equation}
The evaluation kernel contains $\{(\lambda t_2,0):\lambda\in\F_3\}$,
so the dimension is at most $2m-1$. The exact dimension depends on the restriction of $F$ to the slice. We compute it directly in the
examples. Theorem~\ref{thm:codim-two-distribution} assumes that the kernel is exactly this three-element subgroup.

The weight calculation below uses a root count on the plane $U=\langle t_1,t_2\rangle_{\F_3}$. For $b\ne0$ and $a\in\F_q$, put
\[Z^{(2)}(a,b)=\#\left\{(z_1,z_2)\in\F_3^2:f_b^*(-a-z_1t_1-z_2t_2)-z_1=0\right\}.\]
When $f_b^*$ is a nondegenerate quadratic form, the possible values of $Z^{(2)}(a,b)$ and their frequencies as $a$ varies are determined by the
restriction to $U$. Write this restriction in the chosen basis as
\[R_b(z_1,z_2)=f_b^*(z_1t_1+z_2t_2).\]
We use $\tau_b=0$ for rank zero, $\tau_b=1$ for rank one, $\tau_b=H$ for the hyperbolic type, and $\tau_b=A$ for the anisotropic
type. For each type $\tau$, Table~\ref{tab:codim-two-types} defines $\mu_\tau(Z)$.

\begin{table}[!t]
\centering
\caption{Number $\mu_\tau(Z)$ of $a\in\F_q$ giving a prescribed
$Z=Z^{(2)}(a,b)$ when $\tau_b=\tau$. Entries not displayed are zero.}
\label{tab:codim-two-types}
\begin{tabular}{ccl}
\toprule
Type $\tau$ & Possible $Z$ & $\mu_\tau(Z)$\\
\midrule
$0$ & $0,3,9$ & $2q/27,\ 8q/9,\ q/27$\\
$1$ & $0,3,6$ & $q/9,\ 7q/9,\ q/9$\\
$H$ & $2,5$ & $2q/3,\ q/3$\\
$A$ & $1,4$ & $q/3,\ 2q/3$\\
\bottomrule
\end{tabular}
\end{table}

\begin{lemma}[Root counts for quadratic dual phases]\label{lem:codim-two-types} Fix $b\ne0$ and suppose $f_b^*$ is a nondegenerate quadratic form. For each $Z$, the number of $a\in\F_q$ with $Z^{(2)}(a,b)=Z$ is $\mu_{\tau_b}(Z)$ as given in Table~\ref{tab:codim-two-types}.
\end{lemma}
\begin{proof}
View $V=\F_q$ as a vector space over $\F_3$. Write $Q=f_b^*$, with nondegenerate polar form $B_Q(x,y)=Q(x+y)-Q(x)-Q(y)$. On $U$, put
$R=Q|_U$ and define $\ell(z_1t_1+z_2t_2)=z_1$. Because $Q(-x)=Q(x)$ for a quadratic form, the equation defining $Z^{(2)}(a,b)$ for fixed
$a\in V$ becomes
\[Q(-a-z)-\ell(z)=Q(a+z)-\ell(z)=0,\qquad z\in U.\]
Thus $Z^{(2)}(a,b)$ is the number of zeros on $U$ of
\[g_a(z)=Q(a+z)-\ell(z)=R(z)+L_a(z)+Q(a),\qquad L_a(z)=B_Q(a,z)-\ell(z).\]

Set $u_0=t_1$, so that $\ell(u_0)=1$. For $\lambda\in\F_3$ and $z\in U$,
\[g_{a+\lambda u_0}(z)=Q(a+z+\lambda u_0)-\ell(z)=g_a(z+\lambda u_0)+\lambda.\]
Since $z\mapsto z+\lambda u_0$ is a bijection of $U$, it follows that
\[Z^{(2)}(a+\lambda u_0,b)=\#\{z\in U:g_a(z)=-\lambda\}.\]
Thus each three-element orbit $a+\F_3u_0$ contributes one zero count for each of the three level sets of $g_a$.

\emph{Rank two.} Suppose first that $R$ is nondegenerate. The restriction of $B_Q$ to $U\times U$ is then nondegenerate, so there is a unique $z_a\in U$ such that $B_Q(z_a,z)=L_a(z)$ for every $z\in U$. Completing the square gives
\[g_a(z)=R(z+z_a)+Q(a)-R(z_a).\]
Translating $z$ preserves the size of each level set, and adding a constant permutes the levels. Each orbit therefore contributes the three level-set sizes of $R$.

Up to a linear change of variables and multiplication by a nonzero scalar, $R$ is either hyperbolic, with normal form $xy$, or anisotropic, with normal form $x^2+y^2$~\cite{LidlNiederreiter1997}. For $xy$, the zero set consists of the two coordinate axes and has five points. For a nonzero value of $xy$, each of the two nonzero choices of $x$ determines one $y$, giving level-set sizes $(5,2,2)$. For $x^2+y^2$, each nonzero coordinate contributes $1$. The value is $0$ only at the origin, $1$ at the four points with exactly one nonzero coordinate, and $2$ at the four points with both coordinates nonzero. The level-set sizes are $(1,4,4)$. Summing over the $q/3$ orbits gives
\[\mu_H(5)=q/3,\quad \mu_H(2)=2q/3,\qquad\mu_A(1)=q/3,\quad \mu_A(4)=2q/3.\]

\emph{Rank one.} Let $\rad(R)=\langle v\rangle$ and choose $e\in U\setminus\langle v\rangle$. Since $v$ is in the radical,
$B_Q(e,v)=0$ and $2R(v)=B_Q(v,v)=0$. Thus $R(ye+sv)=dy^2$, where $d=R(e)\ne0$ by the rank-one assumption. In these coordinates,
\[g_a(ye+sv)=dy^2+L_a(e)y+L_a(v)s+Q(a).\]
The map $a\mapsto L_a(v)=B_Q(a,v)-\ell(v)$ is an affine surjection onto $\F_3$ because $v\ne0$ and $B_Q$ is nondegenerate. Each value therefore
occurs for $q/3$ parameters. For the $2q/3$ parameters with $L_a(v)\ne0$, each of the three choices of $y$ gives exactly one solution in $s$.
These parameters all give $Z^{(2)}(a,b)=3$.

The remaining $q/3$ parameters satisfy $L_a(v)=0$. They form $q/9$ whole orbits because $B_Q(u_0,v)=0$ implies $L_{a+\lambda u_0}(v)=L_a(v)$ for all $\lambda\in\F_3$. For these parameters $g_a$ is independent of $s$. Completing the square in $y$ shows that its levels in the $y$ coordinate have the same sizes as those of $dy^2$, which takes the value $0$ once and $d$ twice. Each solution in $y$ allows all three values of $s$, so each orbit contributes one parameter for each of the zero counts $0,3,6$. Combining the two subsets gives
\[\mu_1(0)=q/9,\quad \mu_1(3)=7q/9,\quad \mu_1(6)=q/9.\]

\emph{Rank zero.} Finally suppose that $R=0$ on $U$. Consider the affine map
\[\Psi:V\longrightarrow U^*,\qquad a\longmapsto L_a.\]
Every functional on $U$ extends to a functional on $V$. By nondegeneracy, the extension has the form $B_Q(a,\cdot)$ for some $a\in V$. Thus the
linear part $a\mapsto B_Q(a,\cdot)|_U$ of $\Psi$ is surjective, and each of the nine fibers of $\Psi$ has size $q/9$.

If $L_a\ne0$, the equation $g_a(z)=0$ is $L_a(z)=-Q(a)$, which has three solutions since $\ker L_a$ has size three. The eight nonzero fibers thus contribute $8q/9$ parameters with $Z^{(2)}(a,b)=3$.

Since $R=0$, its polar form $B_Q|_{U\times U}$ also vanishes. It follows that $L_{a+\lambda u_0}(z)=L_a(z)+\lambda B_Q(u_0,z)=L_a(z)$ for every $z\in U$, so $\Psi^{-1}(0)$ consists of $q/27$ orbits. For a parameter in this fiber, $g_a$ is constant on $U$. Its three level sets have sizes $9,0,0$, so each orbit contributes one parameter with $Z=9$ and two with $Z=0$. Consequently,
\[\mu_0(0)=2q/27,\quad \mu_0(3)=8q/9,\quad \mu_0(9)=q/27.\]
The three rank cases give all entries of Table~\ref{tab:codim-two-types}.
\end{proof}

We now relate the root count to the weight of the corresponding word using character orthogonality.

\begin{proposition}[Weight formula on a codimension-two slice]\label{prop:codim-two-weights}
For $b\ne0$,
\[\wt\bigl(c^{(2)}(a,b)\bigr)=\frac{2q}{27}-\frac{\epsilon_b r}{9}\bigl(Z^{(2)}(a,b)-3\bigr).\]
If $F$ is Dembowski--Ostrom, then
\[Z^{(2)}(a,b)\in\{0,1,2,3,4,5,6,9\}.\]
For $b=0$, every word has weight in $\{0,q/9,2q/27\}$. In all cases,
\[d\left((\C_{F;t_1,t_2}^{(1,0)})^\perp\right)\geq5.\]
\end{proposition}
\begin{proof}
Let
\[ N^{(2)}(a,b)=\#\{x\in H_{t_1,t_2}^{(1,0)}:\Tr(ax+bF(x))=0\}.\]
Since the coordinate set has size $q/9$, we have
\[\wt(c^{(2)}(a,b))=\frac q9-N^{(2)}(a,b).\]
We first consider $b\neq0$. Character orthogonality for the conditions $\Tr(t_1x)=1$, $\Tr(t_2x)=0$, and $\Tr(ax+bF(x))=0$ gives
\begin{align*}
 N^{(2)}(a,b)=\sum_{x\in\F_q}\frac1{27}\sum_{u,v_1,v_2\in\F_3}\zetaT^{v_1(\Tr(t_1x)-1)}\zetaT^{v_2\Tr(t_2x)}\zetaT^{u (f_b(x)+\Tr(ax))}
 =\frac1{27}\sum_{u,v_1,v_2\in\F_3}\zetaT^{-v_1}\sum_{x\in\F_q}\zetaT^{u f_b(x)+\Tr((ua+v_1t_1+v_2t_2)x)}.
\end{align*}
When $u=0$, additive-character orthogonality and the linear independence of $t_1,t_2$ show that only $(v_1,v_2)=(0,0)$ contributes. These terms
therefore contribute $q/27$ to $N^{(2)}(a,b)$.

For $u\in\F_3^*$, set $z_i=u^{-1}v_i$, so $v_i=uz_i$. The inner field sum is
\begin{align*}
 \sum_{x\in\F_q}\zetaT^{u f_b(x)+\Tr(u(a+z_1t_1+z_2t_2)x)}=\sigma_u\bigl(W_b(-a-z_1t_1-z_2t_2)\bigr)
=\epsilon_br\zetaT^{u f_b^*(-a-z_1t_1-z_2t_2)},
\end{align*}
where $\sigma_u$ is the automorphism $\zetaT\mapsto\zetaT^u$, and the last equality follows from~\eqref{eq:weakly-regular-walsh}. Including the factor $\zetaT^{-v_1}=\zetaT^{-uz_1}$ gives the phase
\[\zetaT^{u(f_b^*(-a-z_1t_1-z_2t_2)-z_1)}.\]
Consequently, the terms with $u\neq0$ contribute
\[\frac{\epsilon_br}{27}\sum_{(z_1,z_2)\in\F_3^2}\sum_{u\in\F_3^*}\zetaT^{u(f_b^*(-a-z_1t_1-z_2t_2)-z_1)}.\]
For $y\in\F_3$, character orthogonality gives
\[\sum_{u\in\F_3^*}\zetaT^{uy}=\begin{cases}2,&y=0,\\-1,&y\neq0,\end{cases}=3\mathbf 1_{\{y=0\}}-1.\]
Applying this to the nine pairs $(z_1,z_2)$, the double sum is $3Z^{(2)}(a,b)-9=3(Z^{(2)}(a,b)-3)$. Hence
\begin{align*}
 N^{(2)}(a,b)&=\frac q{27}+\frac{\epsilon_br}{9}(Z^{(2)}(a,b)-3),\\
 \wt(c^{(2)}(a,b))&=\frac q9-N^{(2)}(a,b) =\frac{2q}{27}-\frac{\epsilon_br}{9}(Z^{(2)}(a,b)-3),
\end{align*}
which is the asserted formula.

If $F$ is Dembowski--Ostrom, Proposition~\ref{prop:quadratic-completion} shows that $f_b^*$ is a nondegenerate quadratic form. We can therefore
apply Lemma~\ref{lem:codim-two-types}. Taking the union of the entries in the second column of Table~\ref{tab:codim-two-types} gives the stated set of root counts.

Now suppose $b=0$. If $a\in\langle t_1,t_2\rangle_{\F_3}$, write $a=\lambda_1t_1+\lambda_2t_2$. On the slice, $\Tr(ax)=\lambda_1$, so the corresponding word has weight $0$ when $\lambda_1=0$ and weight $q/9$ otherwise. If $a\notin\langle t_1,t_2\rangle_{\F_3}$, the three trace functionals associated with $t_1,t_2,a$ are linearly independent. Every triple of trace values then has $q/27$ preimages, so each value of $\Tr(ax)$ occurs $q/27$ times on the slice and the weight is $2q/27$. This proves the asserted weight possibilities for $b=0$.

It remains to prove the dual-distance bound. On the slice, $\Tr(t_1x)=1$, so the constant row in the generator columns
$P_x=(1,x,F(x))^{\mathsf T}$ is already the trace row corresponding to $t_1$. The columns indexed by $H_{t_1,t_2}^{(1,0)}$ are therefore a subset of those indexed by $H_{t_1}$ in the one-layer construction. Any dependence among at most four selected columns would also be such a dependence among columns indexed by $H_{t_1}$, contradicting Theorem~\ref{thm:dual-distance}. Hence $d((\C_{F;t_1,t_2}^{(1,0)})^\perp)\geq5$.
\end{proof}

To obtain the full weight distribution, we combine the root counts with the weight formula and account for the evaluation kernel. For
$\epsilon\in\{1,-1\}$ and $\tau\in\{0,1,H,A\}$, put
\[n_{\epsilon,\tau}=\#\{b\in\F_q^*: \epsilon_b=\epsilon,\ \tau_b=\tau\}.\]

\begin{theorem}\label{thm:codim-two-distribution}
Assume~\eqref{eq:main-assumptions}, that every $f_b^*$ with $b\ne0$ is a nondegenerate quadratic form, and that the evaluation kernel
in~\eqref{eq:codim-two-code} is exactly $\{(\lambda t_2,0):\lambda\in\F_3\}$. Let $B_w$ be given by
\[B_0=1,\qquad B_{q/9}=2,\qquad B_{2q/27}=q/3-3,\]
and $B_w=0$ otherwise. Then the weight distribution of $\C_{F;t_1,t_2}^{(1,0)}$ is
\begin{align}
A_w=B_w+\frac13\sum_{\substack{\epsilon\in\{\pm1\}\\\tau\in\{0,1,H,A\}}}n_{\epsilon,\tau}\sum_{Z=0}^{9}\mu_\tau(Z)\,\mathbf{1}\left\{
w=\frac{2q}{27}-\frac{\epsilon r}{9}(Z-3)\right\}.
\label{eq:codim-two-distribution}
\end{align}
Thus the weight distribution is completely determined by the eight type numbers $n_{\epsilon,\tau}$.
\end{theorem}

\begin{proof}
Let
\[\Phi:\F_q^2\longrightarrow \C_{F;t_1,t_2}^{(1,0)},\qquad (a,b)\longmapsto c^{(2)}(a,b)\]
be the evaluation map. By hypothesis,
\[\ker\Phi=\{(\lambda t_2,0):\lambda\in\F_3\}.\]
Each codeword has three parameter representations, obtained by replacing $a$ with $a+\lambda t_2$. The parameter classes are the
cosets of the kernel. Thus $|\C_{F;t_1,t_2}^{(1,0)}|=q^2/3$ and the dimension is $2m-1$.

We first determine the contribution from $b=0$. There are $q/3$ parameter classes $a+\F_3t_2$. The three classes contained in $U$ are
represented by $0,t_1$, and $2t_1$. Their words are constant on the slice, giving one word of weight $0$ and two of weight $q/9$.
By Proposition~\ref{prop:codim-two-weights} and its proof, the remaining $q/3-3$ classes have weight $2q/27$. Hence
\[B_0=1,\qquad B_{q/9}=2,\qquad B_{2q/27}=q/3-3.\]

For $b\neq0$, apply Lemma~\ref{lem:codim-two-types} to the nondegenerate quadratic dual phases. Fix $\epsilon\in\{\pm1\}$ and
$\tau\in\{0,1,H,A\}$. For each of the $n_{\epsilon,\tau}$ values of $b$ with $\epsilon_b=\epsilon$ and $\tau_b=\tau$, exactly $\mu_\tau(Z)$
values $a\in\F_q$ give $Z^{(2)}(a,b)=Z$.
Proposition~\ref{prop:codim-two-weights} gives their weight
\[w_\epsilon(Z)=\frac{2q}{27}-\frac{\epsilon r}{9}(Z-3).\]
Consequently, before identifying parameter representations, the number of pairs $(a,b)$ with $b\neq0$ that give weight $w$ is
\[\sum_{\substack{\epsilon\in\{\pm1\}\\\tau\in\{0,1,H,A\}}}n_{\epsilon,\tau}\sum_{Z=0}^{9}\mu_\tau(Z)\mathbf 1\!\left\{w=w_\epsilon(Z)\right\}.\]
Each word is counted three times, by $(a,b)$, $(a+t_2,b)$, and $(a+2t_2,b)$. Dividing the last display by $3$ and adding the $b=0$ contribution $B_w$ gives exactly \eqref{eq:codim-two-distribution}.

Finally, the multiplicities account for all words. Indeed,
\[\sum_w B_w=\frac q3,\qquad\frac13\sum_{\epsilon,\tau}n_{\epsilon,\tau}\sum_Z\mu_\tau(Z)=\frac13(q-1)q.\]
Their sum is $q^2/3$, as required by the kernel computation.
\end{proof}

To use~\eqref{eq:codim-two-distribution}, we count each combination of a restricted type $\tau_b$ and a Walsh sign $\epsilon_b$ of the
ambient component $f_b$. These eight counts depend on $F$ and the plane $U$.

\section{Specific Constructions and Examples}
\label{sec:constructions}

The preceding results identify what we need to verify for each family. We check planarity and weak regularity, then examine the relevant
kernel and five-column conditions where needed. For quadratic components, completing the square also evaluates the character sums.

\subsection{Quadratic Weil Sums and Monomial Constructions}

We first derive the standard completion formula in a form useful for producing explicit examples. Suppose $F$ is a planar Dembowski--Ostrom polynomial. For $b\in\F_q^*$, put $Q_b(x)=\Tr(bF(x))$. Since $F$ is Dembowski--Ostrom, the polar form of $Q_b$ is bilinear. By nondegeneracy of
the trace pairing there is a unique linearized map $L_b$ such that
\[Q_b(x+y)-Q_b(x)-Q_b(y)=\Tr\bigl(yL_b(x)\bigr).\]
\begin{proposition}\label{prop:quadratic-completion}
The map $L_b$ is a permutation of $\F_q$. If $x_0$ is the unique solution of $L_b(x_0)=\lambda$, then
\[\sum_{x\in\F_q}\zetaT^{\Tr(bF(x)+\lambda x)}=\epsilon_b3^{m/2}\zetaT^{-\Tr(bF(x_0))}.\]
The sign $\epsilon_b$ is determined by the discriminant of the symmetric matrix representing $Q_b$. More precisely, if $M_b$ represents $Q_b$ over $\F_3$ and $\eta_3$ is the quadratic character of $\F_3$, then $\epsilon_b=(-1)^{m/2}\eta_3(\det M_b)$.
\end{proposition}

\begin{proof}
We first prove that $L_b$ has trivial kernel. By its definition,
\[B_{Q_b}(x,y):=Q_b(x+y)-Q_b(x)-Q_b(y)=\Tr\bigl(yL_b(x)\bigr).\]
Suppose $L_b(h)=0$. Then, for every $x\in\F_q$,
\begin{align*}
 0=B_{Q_b}(h,x)=\Tr\bigl(b(F(h+x)-F(h)-F(x))\bigr)=\Tr\bigl(b(D_hF(x)-D_hF(0))\bigr),
\end{align*}
where $D_hF(x)=F(x+h)-F(x)$ and $D_hF(0)=F(h)-F(0)=F(h)$. If $h\ne0$, planarity says that $D_hF$ permutes $\F_q$. As $x$ varies,
$D_hF(x)-D_hF(0)$ therefore runs through every element of $\F_q$. The last display would imply $\Tr(by)=0\qquad\text{for every }y\in\F_q$, which contradicts $b\ne0$ and the nondegeneracy of the trace pairing. Hence $\ker L_b=\{0\}$. Since $L_b$ is an $\F_3$-linear map on the finite space $\F_q$, it is a permutation. This also shows that $Q_b$ is nondegenerate: its radical is precisely $\ker L_b$.

Let $x_0$ be the unique element such that $L_b(x_0)=\lambda$.  Symmetry of the polar form and the definition of $L_b$ give
\begin{align*}
 B_{Q_b}(x,x_0)=B_{Q_b}(x_0,x)=\Tr\bigl(xL_b(x_0)\bigr)=\Tr(\lambda x).
\end{align*}
Therefore, for every $x\in\F_q$,
\begin{align*}
 Q_b(x+x_0)=Q_b(x)+Q_b(x_0)+B_{Q_b}(x,x_0)=Q_b(x)+Q_b(x_0)+\Tr(\lambda x),
\end{align*}
and so
\[Q_b(x)+\Tr(\lambda x)=Q_b(x+x_0)-Q_b(x_0).\]
The translation $x\mapsto x+x_0$ permutes $\F_q$. Thus the perturbed exponential sum is
\begin{align*}
 \sum_{x\in\F_q}\zetaT^{Q_b(x)+\Tr(\lambda x)}=\zetaT^{-Q_b(x_0)}\sum_{x\in\F_q}\zetaT^{Q_b(x+x_0)}
 =\zetaT^{-Q_b(x_0)}\sum_{x\in\F_q}\zetaT^{Q_b(x)} =\zetaT^{-\Tr(bF(x_0))}\sum_{x\in\F_q}\zetaT^{Q_b(x)}.
\end{align*}

It remains to evaluate the unperturbed quadratic sum and its sign. Choose an $\F_3$-basis of $\F_q$ and write $Q_b(X)=X^{\mathsf T}M_bX$ for a symmetric matrix $M_b$. Nondegeneracy of $Q_b$ implies $\det M_b\ne0$. By a change of basis, there is an invertible matrix $U$ such that
\[U^{\mathsf T}M_bU=\operatorname{diag}(d_1,\ldots,d_m),\qquad d_i\in\F_3^*.\]
The change of variables $X=UY$ and the product form of the diagonal quadratic form yield
\begin{align*}
 \sum_{x\in\F_q}\zetaT^{Q_b(x)}=\prod_{i=1}^{m}\left(\sum_{y\in\F_3}\zetaT^{d_i y^2}\right)=\prod_{i=1}^{m}\bigl(\eta_3(d_i)G_3\bigr)
 =\eta_3\left(\prod_{i=1}^{m}d_i\right)G_3^m=\eta_3(\det M_b)(i\sqrt3)^m=(-1)^{m/2}\eta_3(\det M_b)3^{m/2},
\end{align*}
where $i^2=-1$ and $G_3=\sum_{z\in\F_3^*}\eta_3(z)\zetaT^z=i\sqrt3$ is the quadratic Gauss sum over $\F_3$. The determinants of $M_b$ and $U^{\mathsf T}M_bU$ have the same quadratic character because they differ by the square $(\det U)^2$. Thus $\epsilon_b=(-1)^{m/2}\eta_3(\det M_b)$, and substitution into the completed-square formula proves the proposition.
\end{proof}

With our Walsh convention, the sum in Proposition~\ref{prop:quadratic-completion} is $W_b(-\lambda)$. Since $F(-x)=F(x)$ for a Dembowski--Ostrom polynomial, the dual phase is
\[f_b^*(y)=-\Tr\bigl(bF(L_b^{-1}(y))\bigr).\]
Since $f_b^*=-Q_b\circ L_b^{-1}$, with $L_b^{-1}$ an invertible $\F_3$-linear map, $f_b^*$ is a nondegenerate quadratic form. This verifies the dual-phase hypothesis of Theorem~\ref{thm:codim-two-distribution} for Dembowski--Ostrom sources. Thus the evaluation is fully effective once $L_b^{-1}$ is known. It has the same ``unique root plus phase'' form as the classical evaluations in \cite{Coulter1998a,Coulter1998b}.

Here an \emph{effective evaluation} consists of solving the given linearized permutation equation, evaluating one trace phase, and computing the Walsh sign from the determinant.

We first apply the completion formula to the Gold family. We then consider the Coulter--Matthews family. Let $g=\gcd(m,k)$. The Gold monomial
\[F(x)=x^{3^k+1}\]
is planar when $m/g$ is odd.

\begin{corollary}[Gold family]\label{cor:gold-family}
Let $m\geq6$ be even, let $g=\gcd(m,k)<m$, and suppose that $m/g$ is odd. Put $q=3^m$, $r=3^{m/2}$, and $F(x)=x^{3^k+1}$. Then, for every
$t\in\F_q^*$, the one-layer code $\C_{F,t}$ is a six-weight code with parameters
\[\left[\frac q3,\ 2m,\ \frac{2q}{9}-\frac{2r}{3}\right]\]
and the weight distribution in Table~\ref{tab:weight-distribution}. The two-nonzero-layer code $\widehat{\C}_{F,t}^{\times}$ is a seven-weight code with parameters
\[\left[\frac{2q}{3},\ 2m+1,\ \frac q3\right]\]
and the weight distribution in Table~\ref{tab:nonzero-trace-distribution}. Both dual codes have minimum distance $5$.
\end{corollary}

\begin{proof}
The extension degree $m$ is even and at least $4$, and clearly $F(0)=0$. The condition $m/g$ odd is the planarity condition for the Gold monomial. Moreover, $F$ is Dembowski--Ostrom, since its exponent is $3^k+3^0$. Hence every nonzero component $x\mapsto\Tr(bF(x))$ is a nondegenerate quadratic form and is weakly regular. Thus all the hypotheses of Theorems~\ref{thm:main} and~\ref{thm:nonzero-trace-main} hold, giving the asserted parameters, weight distributions, and dual distances.

We also give an explicit five-column certificate. Under the stated assumptions, $\gcd(3^k+1,q-1)=2$, so the image of the $(3^k+1)$st-power map is the subgroup of squares in $\F_q^*$. Since $m$ is even, $4$ divides $q-1$ and $-1$ is a square. Choose $\omega\in\F_q$ with $\omega^{3^k+1}=-1$. This element satisfies $\omega\ne\pm1$, since $3^k+1$ is even. The two linear functionals $x\mapsto\Tr(tx)$ and $x\mapsto\Tr(t\omega x)$ have a common kernel of dimension at least $m-2$, so choose a nonzero $u$ in that kernel and put $v=\omega u$. Then
\[\Tr(tu)=\Tr(tv)=0,\qquad v\ne\pm u,\]
and, with $d=3^k+1$,
\[F(u)+F(v)=u^d(1+\omega^d)=0.\]
Consequently~\eqref{eq:five-criterion} holds. Proposition~\ref{prop:exact-five} gives the five-column relation centered at every coordinate of $H_t$, and the same relation holds on either nonzero trace layer.
\end{proof}

The Coulter--Matthews family also includes nonquadratic planar monomials,
\[F(x)=x^{(3^s+1)/2},\qquad s\text{ odd},\quad \gcd(s,m)=1.\]
The allowed value $s=1$ gives the square function.
\begin{corollary}[Coulter--Matthews family]\label{cor:cm-family}
Let $m\geq4$ be even, let $s$ be odd with $\gcd(s,m)=1$, and put $q=3^m$, $r=3^{m/2}$, and $F(x)=x^{(3^s+1)/2}$. Then, for every $t\in\F_q^*$, the one-layer code $\C_{F,t}$ is a six-weight code with parameters
\[\left[\frac q3,\ 2m,\ \frac{2q}{9}-\frac{2r}{3}\right]\]
and the weight distribution in Table~\ref{tab:weight-distribution}. The two-nonzero-layer code $\widehat{\C}_{F,t}^{\times}$ is a seven-weight code with parameters
\[\left[\frac{2q}{3},\ 2m+1,\ \frac q3\right]\]
and the weight distribution in Table~\ref{tab:nonzero-trace-distribution}. Both dual distances equal $5$.
\end{corollary}

\begin{proof}
Here $m$ is even and at least $4$, and $F(0)=0$. The assumptions that $s$ is odd and $\gcd(s,m)=1$ make $F$ planar. All of its nonzero components are weakly regular bent functions~\cite{HuZhangShao2017}. Hence~\eqref{eq:main-assumptions} holds. Theorems~\ref{thm:main} and~\ref{thm:nonzero-trace-main} give the parameters and distributions, and their MacWilliams calculations give dual distance exactly $5$.
\end{proof}

The nonquadratic members of this family also give the two trace-layer distributions. Their dual phases have explicit trace representations~\cite{HuZhangShao2017}.

\subsection{A Quartic Planar Trinomial Family}

The same completion method applies to planar trinomials. For the quartic family below, the associated linearized equation and its conjugate form a two-variable linear system.

Let $Q=3^e$, $K=\F_{Q^4}$, and let $a,b\in K^*$ satisfy one of the planar conditions in~\cite[Theorem 6]{ChenMesnager2023}. Define
\[P_{a,b}(x)=x^{Q^3+Q}+a x^{Q^2+1}+b x^2.\]
These trinomials are generally not equivalent to planar monomials \cite{ChenMesnager2023}.

\begin{corollary}[Quartic planar trinomial family]\label{cor:quartic-family} Put $q=|K|=3^{4e}$ and $r=3^{2e}$. For every $t\in K^*$, the one-layer code $\C_{P_{a,b},t}$ is a six-weight ternary code with parameters
\[\left[3^{4e-1},\ 8e,\ 2\cdot3^{4e-2}-2\cdot3^{2e-1}\right]\]
and the weight distribution in Table~\ref{tab:weight-distribution}, with $q=3^{4e}$ and $r=3^{2e}$. The two-nonzero-layer code $\widehat{\C}_{P_{a,b},t}^{\times}$ is a seven-weight ternary code with parameters
\[\left[2\cdot3^{4e-1},\ 8e+1,\ 3^{4e-1}\right]\]
and the weight distribution in Table~\ref{tab:nonzero-trace-distribution} under the same substitution. Both dual distances equal $5$. If there
exist $u,v\in K^*$ satisfying~\eqref{eq:five-criterion}, they give explicit five-column relations centered at every selected coordinate.
\end{corollary}

\begin{proof}
The extension degree is $m=4e\geq4$, hence it is even, and $P_{a,b}(0)=0$. The coefficient assumptions from \cite[Theorem 6]{ChenMesnager2023} ensure that $P_{a,b}$ is planar. Its three exponents are
\[Q^3+Q=3^{3e}+3^e,\qquad Q^2+1=3^{2e}+3^0,\qquad 2=3^0+3^0,\]
so $P_{a,b}$ is Dembowski--Ostrom. Therefore its nonzero components are nondegenerate quadratic forms and are weakly regular. All the hypotheses of Theorems~\ref{thm:main} and~\ref{thm:nonzero-trace-main} are satisfied. Substituting $m=4e$, $q=3^{4e}$, and $r=3^{2e}$ gives the stated parameters, weight distributions, and exact dual distances. When \eqref{eq:five-criterion} holds, Proposition~\ref{prop:exact-five}
supplies the explicit relation, which also applies to both nonzero layers.
\end{proof}

For $c\in K^*$, the adjoint in the completion formula above is particularly simple. Expanding $P_{a,b}(x+y)-P_{a,b}(x)-P_{a,b}(y)$ and moving every Frobenius power of $y$ through the trace gives the four contributions
\[c^{Q^3}X^{Q^2},\qquad c^QX^{Q^2},\qquad caX^{Q^2},\qquad (ca)^{Q^2}X^{Q^2}\]
from the first two monomials, and the contribution $2bcX$ from $bx^2$. Therefore
\[L_c(X)=A_cX^{Q^2}+B_cX,\]
where
\[A_c=c^{Q^3}+c^Q+ca+(ca)^{Q^2},\qquad B_c=2bc.\]
Write $\overline z=z^{Q^2}$ and
\[\Delta_c=B_c\overline{B_c}-A_c\overline{A_c}.\]
The equation $L_c(x_0)=\lambda$ and its $Q^2$-conjugate form the linear system
\[\begin{pmatrix}B_c&A_c\\\overline{A_c}&\overline{B_c}\end{pmatrix}\begin{pmatrix}x_0\\\overline{x_0}\end{pmatrix}
 =\begin{pmatrix}\lambda\\\overline\lambda\end{pmatrix}.\]
Its determinant is $\Delta_c$. To see that it is nonzero, use the permutation property of $L_c$ from
Proposition~\ref{prop:quadratic-completion}. If $A_c=0$, then $B_c\ne0$ and $\Delta_c=B_c\overline{B_c}\ne0$. If $A_c\ne0$ and $\Delta_c=0$,
the element $-B_c/A_c$ has norm $1$ from $K$ to $\F_{Q^2}$. The map $x\mapsto x^{Q^2-1}$ from $K^*$ has image equal to this norm-one
subgroup~\cite{LidlNiederreiter1997}. There would therefore be a nonzero $x$ with $x^{Q^2-1}=-B_c/A_c$, giving $L_c(x)=0$, a contradiction.
Thus $\Delta_c\ne0$, and Cramer's rule yields
\begin{equation}
 x_0=\frac{\lambda\overline{B_c}-A_c\overline\lambda}{\Delta_c}.
 \label{eq:quartic-root}
\end{equation}
Substituting~\eqref{eq:quartic-root} into Proposition~\ref{prop:quadratic-completion}, with this adjoint, gives the effective evaluation
\begin{equation}
 \sum_{x\in K}\zetaT^{\Tr_{K/3}(cP_{a,b}(x)+\lambda x)}=\epsilon_c3^{2e}\zetaT^{-\Tr_{K/3}(cP_{a,b}(x_0))}.
 \label{eq:quartic-sum}
\end{equation}
To evaluate~\eqref{eq:quartic-sum}, we use field conjugation, invert $\Delta_c$, and evaluate $P_{a,b}$ once. The sign comes from the
determinant in Proposition~\ref{prop:quadratic-completion}.

\begin{example}\label{ex:quartic}
Let
\[K=\F_3[\gamma]/(\gamma^4+\gamma+2),\qquad \operatorname{ord}(\gamma)=80,\]
and take
\[P(x)=x^{30}+\gamma^5x^{10}+\gamma^7x^2.\]
All nonzero derivatives of $P$ are permutations. On $H=\{x\in K:\Tr_{K/3}(x)=1\}$, complete enumeration gives a $[27,8,12]$ code with weight enumerator
\[1+144z^{12}+1638z^{15}+2940z^{18}+1746z^{21}+90z^{24}+2z^{27}.\]
The enumeration is performed by listing the 27 elements of $H$, forming the eight trace rows $\Tr(\gamma^i x)$ and $\Tr(\gamma^iP(x))$ for $0\le i<4$, and evaluating all $3^8$ coefficient vectors. The seven coefficients sum to $3^8$, and the nonzero weights agree with Table~\ref{tab:weight-distribution} for $q=81$, $r=9$.

Taking $u=\gamma^{45}$ and $v=\gamma^{25}$ gives
\[\Tr(u)=\Tr(v)=0,\qquad v\ne\pm u,\qquad P(u)+P(v)=0.\]
Thus~\eqref{eq:five-criterion} holds and the dual has parameters $[27,19,5]$.

On the union $D^{\times}=\{x\in K:\Tr_{K/3}(x)\neq0\}$, the extended construction~\eqref{eq:nonzero-trace-code} gives a $[54,9,27]$ code whose
dual has parameters $[54,45,5]$. Its weight enumerator is
\[\begin{aligned}1+4z^{27}+2322z^{30}+3996z^{33}+6714z^{36}+4644z^{39}+1998z^{42}+4z^{54}.
\end{aligned}\]
Again, the result was verified by complete enumeration, now of all $3^9$ codewords. The extra row is the constant row required by
\eqref{eq:nonzero-trace-code}; the listed coefficients sum to $3^9$ and agree with Table~\ref{tab:nonzero-trace-distribution}.
\end{example}

\subsection{A Recently Discovered Sporadic Planar Trinomial over $\F_{3^6}$}

We next apply the construction to a sporadic planar trinomial. Its quadratic components give an explicit linearized equation over $\F_{3^6}$,
and the choice $t=1$ admits an explicit five-column certificate.

For the computations, use the model $K=\F_3[X]/(X^6+X+2)$ and let
$\alpha$ be the class of $X$. It has multiplicative order $728$, so
$\rho=\alpha^{91}$ lies in $\F_9$ and has order $8$.
The sporadic construction in~\cite{AndreoliEtAl2025} gives
\[F_1(x)=\rho x^{30}+x^{10}+x^2.\]
The coefficient in that construction is a primitive element of $\F_9$
obtained from Magma's field generator. Frobenius conjugation replaces
$\rho$ by $\rho^3$, and the change of variables $\rho^{-2}F_1(\rho x)$
replaces $\rho$ by $-\rho$. These operations relate all four primitive
elements of $\F_9$ and preserve the CCZ class.
The exponents are $30=3^3+3$, $10=3^2+1$, and $2=1+1$, so this is a Dembowski--Ostrom polynomial.

\begin{corollary}[Sporadic planar trinomial]\label{cor:sporadic-family}
For every $t\in\F_{3^6}^*$, the one-layer code $\C_{F_1,t}$ is a six-weight ternary code with parameters $[243,12,144]$ and the weight distribution in Table~\ref{tab:weight-distribution}, with $q=729$ and $r=27$. The two-nonzero-layer code $\widehat{\C}_{F_1,t}^{\times}$ is a seven-weight ternary code with parameters $[486,13,243]$ and the weight distribution in Table~\ref{tab:nonzero-trace-distribution} under the same substitution. Both dual distances equal $5$. For $t=1$, the five-column relation has explicit directions $u=1$ and $v=\rho^6$.
\end{corollary}

\begin{proof}
Here $m=6$ is even and at least $4$, and $F_1(0)=0$. The cited construction in~\cite{AndreoliEtAl2025} proves that $F_1$ is planar. The displayed decompositions of its exponents show that it is Dembowski--Ostrom, so its nonzero components are nondegenerate quadratic forms and are weakly regular. Thus the hypotheses of Theorems~\ref{thm:main} and~\ref{thm:nonzero-trace-main} hold. Substituting $q=729$ and $r=27$ gives the stated parameters, distributions, and exact dual distances.

For the explicit certificate at $t=1$, take $u=1$ and $v=\rho^6$. For $z\in\F_9$, the trace to $\F_3$ factors through $\F_9$, and
$\Tr_{3^6/3^2}(z)=3z=0$. Thus $\Tr(u)=\Tr(v)=0$. Since $\rho$ has order $8$, $v\ne\pm1$. Also, on $\F_9$, $F_1(z)=\rho z^6+2z^2$. The relation $\rho^4=-1$ gives
\[F_1(1)=\rho+2,\qquad F_1(\rho^6)=\rho\,\rho^{36}+2\rho^{12}=-\rho-2.\]
Hence~\eqref{eq:five-criterion} holds, and Proposition~\ref{prop:exact-five} gives the asserted relation on each nonzero trace layer.
\end{proof}

Expanding its polar form term by term and using $\Tr(uy^{3^i})=\Tr(u^{3^{6-i}}y)$ gives, for $c\in\F_{3^6}^*$, the adjoint linearized permutation
\begin{align}
 L_c(X)={}&\bigl((c\rho)^{3^5}+c\bigr)X^9+\bigl((c\rho)^{3^3}+c^{3^4}\bigr)X^{81}+2cX.
 \label{eq:sporadic-adjoint}
\end{align}
The map in~\eqref{eq:sporadic-adjoint} is a permutation by planarity. If $x_0$ is its unique preimage of $\lambda$, then
\begin{equation}
 \sum_{x\in\F_{3^6}}\zetaT^{\Tr(cF_1(x)+\lambda x)}=\epsilon_c27\zetaT^{-\Tr(cF_1(x_0))}.
 \label{eq:sporadic-sum}
\end{equation}
Formula~\eqref{eq:sporadic-sum} is the effective perturbed Weil-sum evaluation needed by the general trace-layer calculation.
Here $\eta_3$ is the quadratic character of $\F_3$ and $\epsilon_c=-\eta_3(\det M_c)$, where $M_c$ is a symmetric matrix representing
the quadratic form $Q_c(x)=\Tr(cF_1(x))$ over $\F_3$. In the polynomial
basis $1,\alpha,\ldots,\alpha^5$, take
\[(M_c)_{ii}=Q_c(\alpha^i),\qquad(M_c)_{ij}=\frac12\left(Q_c(\alpha^i+\alpha^j)-Q_c(\alpha^i)-Q_c(\alpha^j)\right)\quad(i\ne j).\]
Here $0\le i,j<6$ and $1/2=2$ in $\F_3$. These choices give $Q_c(\sum_i x_i\alpha^i)=x^{\mathsf T}M_cx$, since the two symmetric
off-diagonal entries together reproduce the polar term. Thus both $x_0$ and the Walsh sign are obtained by finite-field linear algebra.

\begin{example}\label{ex:sporadic}
For $t=1$, the code $\C_{F_1,1}$ is a $[243,12,144]$ ternary code with weight enumerator
\[\begin{aligned}
 1+10530z^{144}+136242z^{153}+236436z^{162}+139158z^{171}+9072z^{180}+2z^{243}.\end{aligned}\]
This was verified by complete enumeration of all $3^{12}$ codewords. Since $u=1$ and $v=\rho^6$ have absolute trace zero and satisfy
$F_1(u)+F_1(v)=0$, Proposition~\ref{prop:exact-five} gives $d(\C_{F_1,1}^{\perp})=5$. The six displayed nonzero coefficients sum with
the zero word to $3^{12}$ and coincide with Table~\ref{tab:weight-distribution} for $q=729$ and $r=27$.
\end{example}

The sporadic polynomial $F_1$ represents a new CCZ class. The code in Example~\ref{ex:sporadic} nevertheless has the same parameters and
weight enumerator as the Gold code with $(m,k)=(6,2)$. To decide code equivalence in this case, further invariants or an equivalence test
are needed.

\subsection{Codimension-two examples}

We return to the construction in Section~\ref{subsec:codim-two}. The first example has a larger evaluation kernel. The second, from
the Gold family, satisfies the three-element-kernel hypothesis and illustrates the weight distribution formula.
\begin{example}[An exceptional square-function slice]
\label{ex:codim-two-square}
Let $K=\F_3[\gamma]/(\gamma^4+\gamma+2)$, let $F(x)=x^2$, and take $t_1=1$, $t_2=\gamma$. Then~\eqref{eq:codim-two-code} is a $[9,6,3]$
code with weight enumerator
\[1+24z^3+108z^4+108z^5+192z^6+216z^7+54z^8+26z^9.\]
Its dual is the two-weight $[9,3,6]$ code with weight enumerator
\[1+24z^6+2z^9.\]
\emph{Verification.}
Here $m=4$, so $m$ is even and at least $4$. The element $\gamma$ has degree $4$ over $\F_3$, hence $1,\gamma$ are linearly independent. The
function $F(x)=x^2$ satisfies $F(0)=0$, is planar because $D_hF(x)=2hx+h^2$ is a permutation for every $h\neq0$, and is
Dembowski--Ostrom; its nonzero components are therefore weakly regular. Thus the general assumptions and Proposition~\ref{prop:codim-two-weights} apply. However, row reduction of the $8\times9$ trace generator matrix gives rank $6$, so the evaluation kernel has dimension $2$ rather than $1$. The exact-kernel hypothesis of Theorem~\ref{thm:codim-two-distribution} is therefore not satisfied, and that theorem is not used here.

For completeness, form the nine columns indexed by $H_{1,\gamma}^{(1,0)}$ and the eight rows $\Tr(\gamma^i x)$, $\Tr(\gamma^i x^2)$ for $0\leq i<4$. Enumerating the $3^6$ linear combinations of a row basis gives the displayed code weight enumerator. A basis of the three-dimensional orthogonal space, enumerated in the same way, gives the stated dual weight enumerator.
\end{example}

\begin{example}[Gold code on a codimension-two slice]
\label{ex:codim-two-gold}
Let
\[K=\F_3[\alpha]/(\alpha^6+\alpha+2),\qquad \operatorname{ord}(\alpha)=728,\]
and take $F(x)=x^{10}$, $t_1=1$, and $t_2=\alpha$. Then $\C_{F;t_1,t_2}^{(1,0)}$ is a $[81,11,36]$ code whose weight enumerator is
\begin{align*}
1+144z^{36}+6012z^{45}+21870z^{48}+34992z^{51}+46680z^{54}+43740z^{57}+17496z^{60}+6120z^{63}+90z^{72}+2z^{81}.
\end{align*}
Its dual has parameters $[81,70,5]$. Its restricted type numbers are
\[\begin{array}{c|rrrr}
\epsilon & n_{\epsilon,0}&n_{\epsilon,1}&n_{\epsilon,H}&n_{\epsilon,A}\\
\hline
+1&16&96&180&72\\
-1&10&120&144&90
\end{array}.
\]
\emph{Verification.}
We have $m=6$, which is even and at least $4$, and $F(0)=0$. The function $F(x)=x^{10}=x^{3^2+1}$ is the Gold monomial with
$\gcd(6,2)=2$ and $6/2=3$ odd, hence it is planar. It is Dembowski--Ostrom, so its nonzero components are nondegenerate quadratic
forms and are weakly regular. Also $1$ and $\alpha$ are linearly independent over $\F_3$.

The evaluation kernel contains $\{(\lambda\alpha,0):\lambda\in\F_3\}$. Row reduction of the $12\times81$ trace generator matrix gives rank $11$, so the kernel has dimension exactly $1$ and is precisely this subgroup. Thus the kernel hypothesis of Theorem~\ref{thm:codim-two-distribution} is verified.

For each $b\in K^*$, solve the adjoint linearized equation to evaluate $f_b^*(y)$ at $y=0,1,\alpha,1+\alpha$. These values determine the
restricted quadratic form on $\langle1,\alpha\rangle_{\F_3}$; its rank and, in rank two, determinant square class give $\tau_b$. The determinant of the ambient $6\times6$ component matrix gives $\epsilon_b$. Counting the eight possibilities gives the displayed type numbers; each sign row sums to $364$ and the total is $728=q-1$. Theorem~\ref{thm:codim-two-distribution} therefore gives the asserted weight enumerator.

Finally, $u=\alpha^{512}$ and $v=\alpha^{330}$ satisfy $\Tr(u)=\Tr(\alpha u)=\Tr(v)=\Tr(\alpha v)=0$, $v\neq\pm u$, and $F(u)+F(v)=0$. The five-column relation therefore attains the lower bound in Proposition~\ref{prop:codim-two-weights}, giving dual distance exactly $5$. The weight enumerator and the kernel computation give the stated code and dual dimensions.
\end{example}

\subsection{Reproducibility and equivalence}

The field models and generator matrices make the examples reproducible. We also use these matrices to compare the smaller codes up to
permutation equivalence.

We use SageMath to construct trace generator matrices for the one- and two-layer quartic codes in Example~\ref{ex:quartic}, the one-layer
sporadic code in Example~\ref{ex:sporadic}, and the codimension-two Gold code in Example~\ref{ex:codim-two-gold}. We enumerate the
codewords and recover the distributions in Theorems~\ref{thm:main},~\ref{thm:nonzero-trace-main},
and~\ref{thm:codim-two-distribution}, including the specializations in Corollaries~\ref{cor:quartic-family} and~\ref{cor:sporadic-family}.
The computations also verify the five-column relations for dual distance $5$ and recover the eight type counts for the Gold slice.

For the quartic and square-function codes over $\F_{81}$, we encode the coordinates and nonzero codewords as colored graphs. The two
one-layer $[27,8,12]$ codes are permutation equivalent, and both permutation automorphism groups have order $216$. For the two-layer
$[54,9,27]$ codes, the group orders are $54$ for the quartic code and $216$ for the square-function code. These orders rule out permutation
equivalence. The equivalence of the sporadic and Gold $[243,12,144]$ codes remains open.

The accompanying \texttt{computations/} directory contains the SageMath script \texttt{verify\_trace\_codes.sage}, the equivalence script
\texttt{small\_code\_automorphism.py}, and an independent JavaScript verifier \texttt{verify\_trace\_codes.js}. See \texttt{README.md} in that directory for running instructions and \texttt{expected\_output.txt} for the results.

\section{Applications of the Codes}
\label{sec:applications}

For Dembowski--Ostrom sources, translations give the coordinate transitivity needed for support designs. We also use the dual-distance
and five-column results to obtain orthogonal arrays, double-error-correcting duals, and explicit authorized coalitions.

\subsection{Support designs and standard consequences}

For background on support designs and code-based refinements of the Assmus--Mattson method, see~\cite{AssmusKey1992,TangDingXiong2020}.

Throughout this section, assume~\eqref{eq:main-assumptions} and that $F$ is Dembowski--Ostrom. Theorems~\ref{thm:main}
and~\ref{thm:nonzero-trace-main} give dual distance $5$ for both trace-layer codes. We will also use~\eqref{eq:five-criterion} when constructing explicit authorized coalitions.

We first identify a coordinate-transitive subgroup of the automorphism group. Put
\[U_t=\{h\in\F_q:\Tr(th)=0\}.\]
For $h\in U_t$, the translation $\tau_h:x\mapsto x+h$ acts regularly on $H_t$. It also preserves the code. Indeed, for a Dembowski--Ostrom polynomial,
\[F(x+h)=F(x)+F(h)+B_F(x,h),\]
where $x\mapsto B_F(x,h)$ is $\F_3$-linear. Nondegeneracy of the trace pairing gives a unique $\ell_{b,h}\in\F_q$ such that
\[\Tr(bB_F(x,h))=\Tr(\ell_{b,h}x)\quad\text{for all }x.\]
Therefore translating the coordinate $x$ to $x+h$ changes a codeword to
\begin{align*}
 \Tr(a(x+h)+bF(x+h)) =\Tr((a+\ell_{b,h})x+bF(x))+\Tr(ah+bF(h)).
\end{align*}
Put $\kappa=\Tr(ah+bF(h))\in\F_3$. On $H_t$ one has $\kappa=\kappa\Tr(tx)=\Tr(\kappa tx)$, so the translated word is
$c(a+\ell_{b,h}+\kappa t,b)$. Hence $\tau_h$ induces a permutation automorphism of $\C_{F,t}$. Since $U_t$ acts regularly on the affine coset $H_t$, the code is coordinate transitive.

For a nonzero weight $w$, let $\mathcal{P}_w$ be the set of one-dimensional subspaces $\langle c\rangle$ with $c\in\C_{F,t}$ and $\wt(c)=w$. Associate with $\langle c\rangle$ the block $\supp(c)$. Different members of $\mathcal{P}_w$ are allowed to produce the same block in the next statement.

We use the following orbit-counting lemma for support designs~\cite{AssmusKey1992,TangDingXiong2020}.
\begin{lemma}[Coordinate transitivity and support designs]
\label{lem:transitive-support-design}
Let $\C$ be a ternary linear $[n,k]$ code with weight distribution $\{A_w\}$, and suppose a subgroup of its permutation automorphism group acts
transitively on the coordinates. For each nonzero weight $w$, count the support of each one-dimensional subspace generated by a weight-$w$ codeword as a block, retaining repetitions. These blocks form a $1$-design with
\[b_w=\frac{A_w}{2},\qquad \lambda_w=\frac{A_ww}{2n}.\]
\end{lemma}
\begin{corollary}\label{cor:one-designs}
For every nonzero weight $w$ in Table~\ref{tab:weight-distribution}, the supports of the projective codewords in $\mathcal{P}_w$ form a $1$-design with possible repeated blocks. Its parameters are
\[1-\left(\frac q3,w,\lambda_w\right),\qquad b_w=\frac{A_w}{2},\qquad\lambda_w=\frac{3A_ww}{2q}.\]
For the minimum weight
\[d=\frac{2q}{9}-\frac{2r}{3}=\frac{2r(r-3)}9,\]
the blocks are all distinct. Consequently, the minimum-weight supports form the simple design
\[1-\left(\frac{r^2}{3},\frac{2r(r-3)}9,\frac{r(r-1)(r-3)(r+3)}{162}\right)\]
with
\[b=\frac{r^2(r-1)(r+3)}{108}\]
blocks.
\end{corollary}
\begin{proof}
Lemma~\ref{lem:transitive-support-design} applies because the regular translation group $U_t$ is transitive on the coordinate set. It gives the
asserted $1$-design and its parameters.

It remains to prove simplicity at the minimum weight. Suppose two minimum-weight codewords $c$ and $c'$ have the same support and represent distinct one-dimensional subspaces. On that support, the ratios $c'_i/c_i$ take both values $1$ and $2$. Then $c'-c$ is a nonzero codeword whose support is a proper subset of $\supp(c)$, contradicting minimum distance. Thus every minimum-weight support occurs once after quotienting by nonzero scalars. Since
\[ A_d=\frac{r^2(r^2+2r-3)}{54}=\frac{r^2(r-1)(r+3)}{54},\]
the number of blocks is $b=A_d/2=r^2(r-1)(r+3)/108$. Finally,
\[\lambda=\frac{bd}{q/3}=\frac{r^2(r-1)(r+3)}{108}\,\frac{2r(r-3)}9\,\frac3{r^2}=\frac{r(r-1)(r-3)(r+3)}{162},\]
as stated.
\end{proof}

\begin{remark}[Assmus--Mattson test]\label{rem:assmus-mattson}
Consider the sufficient Assmus--Mattson criterion that bounds the number of nonzero weights of $\C_{F,t}$ in $\{1,\ldots,n-s\}$ by
$d^\perp-s$~\cite{AssmusMattson1969,AssmusKey1992}. Here $d^\perp=5$. For design strength $s=2$, the bound is $3$, and for $s=1$ it is $4$. All five weights $w_{-2},\ldots,w_2$ lie in both intervals. Indeed, $n-w_2=r(r-6)/9\ge3$ for $r\ge9$. Thus this sufficient criterion is unmet for either strength. Corollary~\ref{cor:one-designs} follows directly from the coordinate-transitivity argument above.

The sporadic example also shows that the minimum-weight design need not be a $2$-design. A hypothetical $2$-$(243,144,\lambda_2)$ design with $5265$ blocks would have
\[\lambda_2=\frac{5265\binom{144}{2}}{\binom{243}{2}} =\frac{20280}{11},\]
which is not an integer.
\end{remark}

The dual-distance result also gives the following standard consequences.

\begin{corollary}\label{cor:applications}
The codewords of $\C_{F,t}$ form an $\operatorname{OA}(3^{2m},q/3,3,4)$ of index $3^{2m-4}$, and the dual is a double-error-correcting $[q/3,q/3-2m,5]$ code. If \eqref{eq:five-criterion} holds, the generator matrix defines an ideal ternary linear secret-sharing scheme for every dealer coordinate. Coalitions of at most three participants are unauthorized, and explicit minimal authorized coalitions of size four exist.
\end{corollary}

\begin{proof}
Theorem~\ref{thm:main} gives dimension $2m$ and dual distance $5$. Lemma~\ref{lem:factorial-moments}(iii) therefore gives an orthogonal array
of strength $4$ and index $3^{2m}/3^4=3^{2m-4}$. The dual dimension is $q/3-2m$, and minimum distance $5$ allows correction of two errors.

For secret sharing, use the columns $P_x=(1,x,F(x))^{\mathsf T}$ and assume~\eqref{eq:five-criterion}. A coalition can reconstruct the
secret precisely when the dealer column lies in the span of its columns~\cite{CarletDingYuan2005}. Four-column independence therefore
excludes every coalition of at most three participants. For a dealer indexed by $x$, \eqref{eq:five-column-relation} gives
$P_x=P_{x+u}+P_{x-u}+P_{x+v}+P_{x-v}$.
These four participants are distinct and lie in the same trace layer. Every proper subcoalition has at most three members, so the
coalition is minimal. The dealer column is nonzero and each share is one ternary symbol, giving an ideal scheme.
\end{proof}

We next verify the coordinate transitivity needed for the two-layer code. Assume that $F$ is Dembowski--Ostrom. For $h\in U_t$, the translation
$x\mapsto x+h$ preserves each of the two nonzero trace layers. Using the expansion above and putting
\[\kappa=\Tr(ah+bF(h))\in\F_3,\]
we obtain
\begin{align*}
 c+\Tr(a(x+h)+bF(x+h))=c+\kappa+\Tr((a+\ell_{b,h})x+bF(x)).
\end{align*}
Hence translation by $h$ sends $\widehat c(c,a,b)$ to $\widehat c(c+\kappa,a+\ell_{b,h},b)$ and is a permutation automorphism of
$\widehat{\C}_{F,t}^{\times}$. Moreover, $F(-x)=F(x)$, so $x\mapsto-x$ sends $\widehat c(c,a,b)$ to $\widehat c(c,-a,b)$ and interchanges the two nonzero trace layers. The translations act transitively within each layer, while negation interchanges them. Thus the group generated by these maps is transitive on $D_t^{\times}$.

\begin{corollary}[Applications to the two-layer code]
\label{cor:two-layer-applications}
Assume the hypotheses of Theorem~\ref{thm:nonzero-trace-main}, and suppose in addition that $F$ is Dembowski--Ostrom. Then the codewords of
$\widehat{\C}_{F,t}^{\times}$ form an
\[\operatorname{OA}(3^{2m+1},2q/3,3,4)\]
of index $3^{2m-3}$, and its dual is a $[2q/3,2q/3-2m-1,5]$ code. For every nonzero weight, the supports of the projective codewords form a $1$-design, with repetitions allowed.
\end{corollary}

\begin{proof}
Theorem~\ref{thm:nonzero-trace-main} gives dual distance $5$ and dimension $2m+1$. Lemma~\ref{lem:factorial-moments}(iii) gives an orthogonal array of strength $4$, with $3^{2m+1}$ rows and index $3^{2m+1}/3^4=3^{2m-3}$. The dual parameters follow from the length, dimension, and dual distance.

The coordinate-transitivity verification preceding the corollary and Lemma~\ref{lem:transitive-support-design} give the fixed-weight support
$1$-designs.
\end{proof}

\section{Conclusion}

Selecting one nonzero trace layer of a planar graph gives a six-weight ternary code. Keeping both gives seven weights. Under the stated weak
regularity assumptions, the parameters and weight distributions depend only on the extension degree. Character orthogonality gives
the possible weights, and planarity provides the column independence needed to determine their multiplicities from factorial moments.
The MacWilliams identities then give dual distance five in both cases.

For Dembowski--Ostrom sources, adjoint completion evaluates the perturbed Weil sums, and coordinate transitivity yields support designs. The dual distance gives orthogonal arrays and double-error-correcting duals. Explicit five-column relations also give minimal authorized coalitions
of size four. On codimension-two slices, eight counts classify the restricted quadratic forms together with the component Walsh signs when
the dual phases are nondegenerate and the evaluation kernel has size three. These counts determine the weight distribution. Our computations
verify the examples and establish permutation equivalence for the smallest one-layer quartic and square-function codes. Their two-layer
counterparts are permutation inequivalent. Determining the eight counts for further families and deciding whether the sporadic and Gold codes
are equivalent remain open problems.

\end{document}